\documentclass[acmlarge, ,nonacm]{acmart}
\AtBeginDocument{%
  }
\usepackage{booktabs}
\usepackage{tabularx}
\usepackage{multirow}
\usepackage{array}
\usepackage{makecell}
\usepackage{rotating}
\usepackage{pdflscape}
\usepackage{graphicx}
\usepackage{placeins}
\usepackage{longtable}
\usepackage{placeins}
\usepackage{afterpage}
\usepackage{rotating}

\setcopyright{none}
\acmDOI{}

\begin{document}

\title{Reinforcement Learning for Network Science: A Comprehensive Survey}

\author{Harshith Kumar Yadav}
\email{e.23csz0002@iitrpr.ac.in}
\orcid{0009-0000-4218-7772}
\affiliation{%
  \institution{Indian Institute of Technology Ropar}
  \city{Ropar}
  \state{Punjab}
  \country{India}
}

\author{Shashi Shekhar Jha}

\affiliation{%
  \institution{Indian Institute of Technology Ropar}
  \city{Ropar}
  \state{Punjab}
  \country{India}}
  \orcid{0000-0002-1375-2266}
 \email{shashi@iitrpr.ac.in}

\author{Akrati Saxena}
\affiliation{%
  \institution{Leiden Institute of Advanced Computer Science, Leiden University}
  \city{Leiden}
  \country{The Netherlands}}
\orcid{0000-0002-7151-6309}
 \email{a.saxena@liacs.leidenuniv.nl}
\renewcommand{\shortauthors}{Yadav et al.}

\begin{abstract}

Network science provides a fundamental framework for analyzing complex systems of interconnected entities. Many network science problems, including influence maximization, link prediction, resource allocation, and network robustness, involve sequential decision-making, where each action influences subsequent network states and decision-making opportunities. Traditional graph-theoretic and optimization approaches often face challenges related to computational complexity, reliance on strong modeling assumptions, and limited adaptability. Reinforcement Learning (RL) offers a promising alternative by enabling agents to learn adaptive decision-making policies through interactions with graph-structured environments. Recent advances in deep RL and network representation learning have further enhanced the scalability and generalizability of these approaches. This survey provides a comprehensive review of RL-based methods for network science, categorizing them by application and presenting a unified methodological taxonomy based on RL paradigms, network representation learning, and reward design. We further examine their decision-making mechanisms and limitations and discuss open challenges, emerging trends, and future research directions.

\end{abstract}

\ccsdesc[500]{Computing methodologies~Reinforcement learning}
\ccsdesc[500]{Human-centered computing~Social network analysis}
\ccsdesc[300]{Information systems~Data mining}

\keywords{Network Science, Reinforcement Learning, Graph Representation Learning, Influence Maximization, Rumor Blocking, Opinion Modeling, Community Detection, Resource Allocation, Link Prediction, Robustness}

\maketitle

\section{Introduction}

Many real-world systems are organized as networks, where entities interact, communicate, influence, and depend on each other. These systems can be represented as graphs $G=(V,E)$, where nodes $V$ represent entities and edges $E$ represent relationships among them. Network science studies the structure, dynamics, and behavior of networks, including how networks emerge and evolve, how information propagates, how communities form, and how interventions can influence network behavior~\cite{newman2018networks}. It covers a broad range of problems, including influence maximization~\cite{10.1145/956750.956769, singh2026afim}, rumor blocking~\cite{budak2011limiting}, opinion modeling~\cite{peralta2025opinion, saxena2020mitigating}, link prediction~\cite{10.1145/956863.956972}, community detection~\cite{li2024comprehensive, arya2022node}, resource allocation~\cite{han2008resource}, and network robustness~\cite{freitas2022graph}. Solving these problems has significant societal and economic implications, with applications in viral marketing~\cite{10.1145/956750.956769}, public health campaigns~\cite{KIM2015145}, epidemic control~\cite{RevModPhys.87.925}, misinformation mitigation~\cite{saxena2021fake, budak2011limiting}, fraud detection~\cite{rao2026fraud, saxena2022nodesim}, network disruption~\cite{miller2022community}, and transportation planning~\cite{BARTHELEMY20111}.

Traditionally, network science problems have been addressed using graph-theoretic algorithms, probabilistic models, combinatorial optimization techniques, and structural heuristics. For example, influence maximization aims to identify a set of seed nodes that maximizes information spread in a network~\cite{10.1145/956750.956769}. Graph-theoretic approaches exploit structural properties such as node connectivity, centrality, and community structure~\cite{saxena2020centrality} to identify influential nodes, while probabilistic diffusion models, such as the Independent Cascade (IC) and Linear Threshold (LT) models, characterize information propagation~\cite{10.1145/956750.956769}. Building on these diffusion models, several optimization and approximation algorithms, including greedy and heuristic algorithms, have been developed to efficiently identify influential seed sets~\cite{10.1145/1281192.1281239,doi:10.1137/1.9781611973402.70,10.1145/2723372.2723734,10.1145/3183713.3183749,10.1145/2882903.2915207}. Similar approaches have been developed for other network science problems by exploiting network structure and dynamics to optimize task-specific objectives.

Despite their effectiveness, traditional approaches face several limitations related to computational complexity, modeling assumptions, adaptability, and generalizability. Many network optimization problems are computationally hard, making exact optimization impractical for large-scale networks. Moreover, approximation guarantees often rely on mathematical properties such as monotonicity and submodularity, which may not hold when additional objectives or constraints are introduced. Traditional optimization methods are typically designed to solve individual problem instances rather than learn transferable decision-making strategies. Consequently, changes in network structure, hyperparameters, or optimization objectives often require solutions to be recomputed. These limitations become particularly significant in real-world networks, where network structures evolve over time~\cite{NEURIPS2021_58ec72df} and interactions or propagation processes are uncertain~\cite{chen2016robust}.

Beyond these computational challenges, many network science problems involve sequential decision-making, where the effectiveness of each action depends on previously taken actions \cite{NIPS2017_d9896106, Fan2020}. For example, in influence maximization, the marginal influence gain of selecting a node depends on previously selected seeds, while in network robustness, removing a node changes the network structure and the importance of the remaining nodes. Reinforcement Learning (RL) provides a natural framework for addressing such problems by enabling agents to learn decision-making policies through interactions with an environment~\cite{sutton1998reinforcement}. RL can learn policies that capture dependencies between successive actions, optimize long-term objectives, and potentially generalize across different network instances.

However, applying RL to network science problems requires suitable representations of graph-structured environments, as graphs have irregular structures and vary in size and connectivity. Recent advances in Network Representation Learning (NRL), including DeepWalk~\cite{perozzi2014deepwalk}, Node2Vec~\cite{grover2016node2vec}, Structure2Vec~\cite{pmlr-v48-daib16}, Graph Convolutional Networks (GCNs)~\cite{DBLP:conf/iclr/KipfW17}, GraphSAGE~\cite{NIPS2017_5dd9db5e}, and Graph Attention Networks (GATs)~\cite{DBLP:conf/iclr/VelickovicCCRLB18}, enable compact vector representations that capture network structure and attribute information. Combined with advances in Deep Reinforcement Learning (DRL), these techniques have facilitated the development of scalable, adaptive, and generalizable solutions for network science problems~\cite{NEURIPS2020_e7532dbe}.

Recent years have witnessed growing interest in RL-based methods for network science, spanning diverse applications, problem formulations, NRL techniques, and RL paradigms. Existing surveys primarily focus on specific applications or methodological areas~\cite{saxena2024fairsna,Peng2021,CHEN2023110335,8103164,math14142538,hady2025multi}. Nie et al.~\cite{10121200} surveyed graph reinforcement learning, covering NRL methods, adversarial attacks, relational reasoning, and real-world applications. However, a comprehensive review from a network science perspective is lacking, limiting understanding of common methodological principles and shared research challenges. To address this gap, this survey reviews RL-based methods for major network science problems, including influence maximization, rumor blocking, opinion modeling, resource allocation, link prediction, community detection, and network robustness. We present the taxonomy based on RL paradigms, NRL techniques, and reward design to facilitate cross-application comparisons. We next examine their sequential decision-making formulations, methodological developments, and limitations. Finally, we discuss current challenges, emerging trends, and future research directions.

The remainder of this survey is organized as follows. Section~\ref{sec:prelims} introduces the necessary background on network representation learning and reinforcement learning. Section~\ref{sec:taxonomy} presents a unified methodological taxonomy. Section~\ref{sec:methods} reviews RL-based methods for major network science problems. Section~\ref{sec:challenges} discusses open challenges and future research directions. Finally, Section~\ref{sec:conclusion} concludes the survey.

\section{Preliminaries}
\label{sec:prelims}

This section introduces the key concepts in Network Representation Learning (NRL) and Reinforcement Learning (RL) required to understand the methods discussed in subsequent sections. We first describe representative network embedding and Graph Neural Network (GNN) approaches for encoding graph-structured information, followed by the fundamental concepts and major paradigms of RL used in network science.

\subsection{Network Representation Learning}

Network Representation Learning (NRL) addresses the challenges of representing graph-structured data by learning low-dimensional vector representations of nodes~\cite{cui2018survey}, edges, or subgraphs while preserving structural and semantic properties of the underlying graph. For node-level representation learning, consider a graph $G=(\mathcal{V},\mathcal{E})$, the objective of NRL is to learn a mapping $f : \mathcal{V} \rightarrow \mathbb{R}^{d}, \; d \ll |\mathcal{V}|$ such that the resulting embeddings capture relevant structural or semantic relationships among nodes. Classical NRL methods are typically unsupervised and rely on graph traversal or structural relationships~\cite{hamilton2017representation}. These embeddings are widely used as inputs for downstream tasks such as node classification, link prediction, and as compact state representations in RL. Existing approaches discussed in the survey can be broadly categorized into random walk-based and Graph Neural Network (GNN)-based methods~\cite{has2026fairness}.

Random walk-based methods such as DeepWalk~\cite{perozzi2014deepwalk} and Node2Vec~\cite{grover2016node2vec}, generate node sequences through graph traversal and learn embeddings using the skip-gram objective~\cite{mikolov2013efficient}. Unlike DeepWalk, Node2Vec employs biased random walks to capture different neighborhood structures. These classical approaches primarily learn structural representations independently of downstream RL objectives.

GNNs~\cite{gilmer2017neural} extend neural message passing and representation learning to non-Euclidean graph domains~\cite{scarselli2008graph, zhou2020graph, wu2020comprehensive}. GNNs learn node, edge, or graph-level representations by iteratively aggregating information from local neighborhoods, allowing models to jointly capture node attributes and graph topology. GNNs have become a widely used approach for representation learning over graphs and serve as a fundamental component of many graph-based learning systems. At a high level, GNNs can be viewed as feature extractors for graphs, transforming raw structural and attribute information into latent representations.

Most modern GNN architectures follow the Message-Passing Neural Network (MPNN) framework, in which node embeddings are iteratively updated using information from neighbouring nodes. At layer $l$, each node $v$ maintains a hidden representation $h_v^{(l)}$. The update consists of two steps: message aggregation and state update.

\begin{equation*}
\mathbf{m}_v^{(l)} =
\text{AGGREGATE}^{(l)}
\left(
\left\{
\mathbf{h}_u^{(l-1)} : u \in \mathcal{N}(v)
\right\}
\right), \quad \mathbf{h}_v^{(l)} =
\text{UPDATE}^{(l)}
\left(
\mathbf{h}_v^{(l-1)}, \mathbf{m}_v^{(l)}
\right)
\end{equation*}
where $\mathcal{N}(v)$ denotes the neighborhood of node $v$. The aggregation function must be permutation-invariant (sum, mean, max), which ensures the learned representation does not depend on node ordering. This iterative propagation allows information to flow across the graph, so that after $K$ layers, a node’s embedding captures structural information from its $K$-hop neighborhood.

Structure2Vec (S2V)~\cite{pmlr-v48-daib16} is an iterative NRL framework that learns node representations through repeated neighborhood aggregation. It enables the embedding to capture increasingly larger structural contexts within the graph. After several iterations, the learned node embeddings encode both local connectivity patterns and higher-order graph topology. It has been widely adopted in RL for combinatorial optimization problems~\cite{NIPS2017_d9896106}, including influence maximization, where the learned embeddings serve as state representations. 

Graph Convolutional Networks (GCNs)~\cite{DBLP:conf/iclr/KipfW17} generalize the convolution operation from regular grids to graphs by aggregating information from a node’s local neighborhood in a normalized manner. A GCN layer performs a linear transformation followed by neighborhood aggregation using the normalized adjacency matrix. The normalization controls the contribution of nodes with different degrees during message propagation. By stacking multiple GCN layers, information is propagated across progressively larger neighborhoods, allowing nodes to capture multi-hop structural context.

GraphSAGE (Graph Sample and Aggregate)~\cite{NIPS2017_5dd9db5e} is an inductive graph representation learning framework that generates node embeddings by sampling and aggregating features from local neighborhoods. It learns a set of aggregation functions that can generalize to unseen nodes. At each layer, GraphSAGE constructs a node’s embedding by combining its own embedding with an aggregated summary of its neighbors' embeddings. Different aggregation functions, such as mean, LSTM, and pooling aggregators, can be used to summarize neighborhood information. By explicitly sampling a fixed-size neighborhood, GraphSAGE achieves favorable scalability while controlling computational complexity.

Graph Attention Networks (GATs)~\cite{DBLP:conf/iclr/VelickovicCCRLB18} introduce learnable attention coefficients into neighborhood aggregation, allowing neighboring nodes to contribute differently to the updated representation of a node. Rather than assigning the same aggregation weight to all neighbors, GAT computes attention coefficients based on transformed node features. The node embeddings are then updated by combining neighboring features according to their learned attention weights. This is particularly useful in graphs such as social networks, where neighboring nodes may have varying levels of relevance or influence.

In RL settings involving graph-structured environments, GNNs can be employed as state encoders that transform graph topology and node or edge attributes into compact representations. These representations can then be provided to the RL agent for downstream decision-making, thereby connecting graph representation learning with sequential decision-making.

\subsection{Reinforcement Learning}

Reinforcement Learning (RL)~\cite{sutton1998reinforcement} is a computational paradigm for sequential decision-making in which an agent interacts with an environment to maximize a cumulative reward. At each step, an agent observes the state of an environment, selects an action according to some policy ($\pi$), transitions to the next state, and receives a reward as feedback. Through repeated interactions, the agent aims to learn a policy that maximizes the expected cumulative reward, often referred to as the return.

The RL model is mathematically formulated as a Markov decision process (MDP). MDP is a tuple of $\langle\mathcal{S}, \mathcal{A}, \mathcal{P}, \mathcal{R}, \gamma \rangle$. Here $\mathcal{S}$ is the state space, $\mathcal{A}$ is the action space, $\mathcal{P}: \mathcal{S} \times \mathcal{A} \times\mathcal{S} \to [0,1] $ is the state transition probability function often referred to as the model of the environment, that returns the probability of next state given a state and an action, $\mathcal{R}: \mathcal{S} \times \mathcal{A} \to \mathbb{R}$ is the reward function, that assigns a reward to the agent upon taking an action in a state, and $\gamma \in [0,1)$ is the discount factor. A policy $\pi$ defines a mapping from states to a distribution over actions, $\pi:\mathcal{S}\rightarrow\Delta(\mathcal{A})$, where $\pi(a\mid s)$ specifies the probability of selecting action $a$ in state $s$. 

The value function $V^\pi$ represents the expected return that the agent receives when starting from state $s$ and following policy $\pi$ thereafter: $V^{\pi}(s) = \mathbb{E}_{\pi}\left[ G_t \mid S_t = s \right].$  Similarly, the action-value function (or Q-function) $Q^\pi$ is the expected return when starting from state $s$, taking action $a$, and then following policy $\pi$. An important aspect of RL is balancing exploration of potentially useful actions with exploitation of actions already known to perform well. In value-based methods, a commonly used strategy is $\epsilon$-greedy exploration, where a random action is selected with probability $\epsilon$ and a greedy action is selected otherwise.

RL methods can be broadly classified into model-based and model-free approaches based on whether a model of the environment dynamics is used for decision-making. Model-based methods use or learn a model of the environment to predict state transitions and rewards, whereas model-free methods learn value functions or policies directly from interactions with the environment without explicitly modeling the transition dynamics. Model-free approaches are widely used when the environment dynamics are unknown or difficult to model.

Q-learning~\cite{watkins1992q} is a model-free approach that aims to learn the optimal action–value function $Q^*(s,a)$ without requiring prior knowledge of the environment. It is one of the most fundamental RL algorithms and forms the basis of many modern DRL methods. Q-learning iteratively updates estimates of the action–value function using experience gathered through interaction with the environment. Q-Learning is guaranteed to converge based on some standard tabular assumptions~\cite{watkins1992q}. Given a state $s_t$, an action $a_t$, a reward $r_t$, and the next state $s_{t+1}$, Q-learning updates its estimate by bootstrapping from the current estimate of future rewards:

\begin{equation*}
Q(s_t, a_t) \leftarrow
Q(s_t, a_t) +
\alpha
\left(
r_t +
\gamma \max_{a'} Q(s_{t+1}, a')
-
Q(s_t, a_t)
\right)
\end{equation*}
where $\alpha \in (0,1]$ is the learning rate, and the term in the parentheses is the temporal difference (TD) error. 

In recent years, RL has grown significantly due to advances in function approximation and deep learning, giving rise to Deep Reinforcement Learning (DRL) methods. DRL methods make use of neural networks to approximate value functions or policies, enabling RL to scale to high-dimensional state and action spaces. These advances have broadened the applicability of RL beyond controlled environments to real-world settings that contain uncertainty, stochasticity, and strategic interactions. RL algorithms can be further classified into value-based, policy-based, and actor-critic methods. 

\textbf{Value-based methods} aim to learn the approximation of the state value or action value functions and derive a policy by selecting the actions that maximize these values. A commonly used value-based algorithm is the Deep Q-Network (DQN)~\cite{mnih2015human} that extends classical Q-Learning to high-dimensional state spaces. The action-value function is approximated using neural networks $Q_\theta(s,a)$ parameterized with $\theta$. The objective is to minimize the temporal difference (TD) loss:

\begin{equation*}
\mathcal{L}(\theta) =
\mathbb{E}_{(s,a,r,s')}\left[
\left(
r + \gamma \max_{a'} Q_{\theta^-}(s',a')
- Q_{\theta}(s,a)
\right)^2
\right]
\end{equation*}
 Several extensions such as DDQN~\cite{vanHasselt2016DoubleDQN}, Dueling DQN~\cite{wang2016dueling}, PER-DQN~\cite{schaul2015prioritized} have been proposed to address known limitations of DQN, such as overestimation bias and inefficient learning.

\textbf{Policy-based methods} directly parameterize and optimize the policy instead of learning value functions and deriving the policy from it~\cite{lyu2019advances}. A policy is represented as a conditional probability distribution $\pi_\theta(a|s)$ where $\theta$ are the policy parameters. The objective of policy-based methods is to learn the parameters that give the maximum cumulative return, i.e., $J(\theta) =
\mathbb{E}_{\pi_\theta}
\left[
\sum_{t=0}^{\infty} \gamma^t r_t
\right]
\label{eq:policy_obj}$. These methods bypass computing the maximum over the action space at every time step, so they are useful in environments where the action space is continuous or high-dimensional. The policy gradient (PG) theorem is used to solve these policy-based methods. 

\begin{equation*}
\nabla_\theta J(\theta) =
\mathbb{E}_{\pi_\theta}
\left[
\nabla_\theta \log \pi_\theta(a \mid s)
\, Q^{\pi_\theta}(s,a)
\right]
\end{equation*}
This formulation enables gradient ascent on the policy parameters using samples collected from interaction with the environment. There are many methods that make use of this framework to optimize the policy directly. The simplest implementation of this method is the REINFORCE~\cite{williams1992simple} algorithm. While unbiased, it often exhibits high variance, resulting in slow or unstable learning. This is addressed by subtracting a baseline that does not depend on the action, without introducing bias. A standard choice is the state-value function $v^\pi(s)$, leading to the advantage function: $A^\pi(s,a) = Q^\pi(s,a) - V^\pi(s)$. Using the advantage function instead of the action-value function improves learning stability by focusing updates on actions that perform better or worse than expected.

The above methods~\cite{williams1992simple, sutton1999policy} can suffer from instability if policy updates are too aggressive. Trust region approaches are used to solve this issue. These methods constrain policy updates to remain within a trust region around the current policy. The trust region policy optimization (TRPO)~\cite{schulman2015trust} algorithm formalizes this idea by imposing a constraint on the Kullback–Leibler (KL) divergence between successive policies. The proximal policy optimization (PPO)~\cite{schulman2017proximal} algorithm improves on this intuition by introducing a simpler, first-order approximation that uses a clipped surrogate objective.
\begin{figure*}[t]
    \centering
    \includegraphics[width=0.8\textwidth]{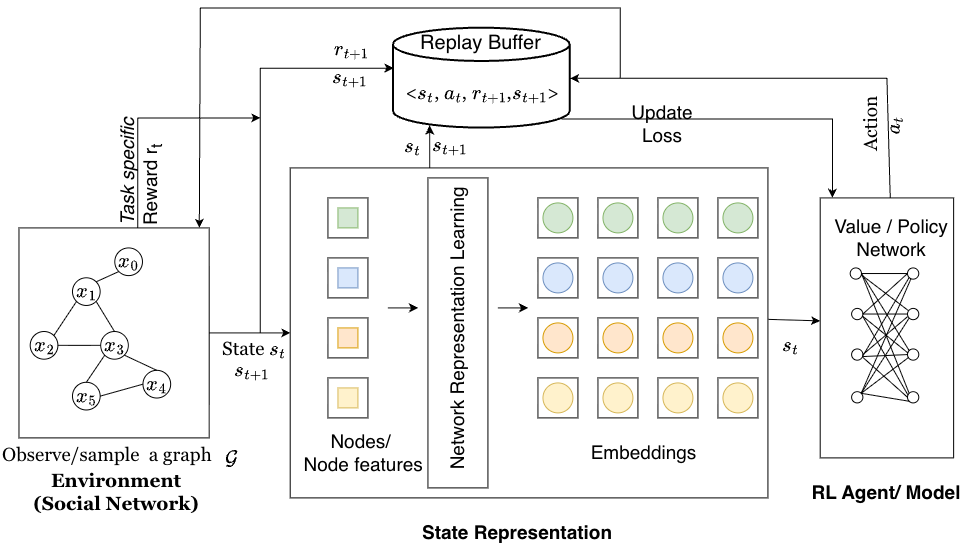}
    \caption{RL framework for network science tasks}
    \Description{A diagram showing the RL framework for network science tasks.}
    \label{fig: Generalmodel}
\end{figure*}

Both the value-based methods and policy-based methods have their advantages and shortcomings. Value-based methods become expensive for high-dimensional action spaces, whereas policy-based methods exhibit high variance. Actor-Critic (AC)~\cite{konda1999actor} combines both value-based and policy-based methods to overcome these shortcomings. It maintains two function approximators, namely an actor and a critic. The actor approximates the policy $\pi_\theta$, and the critic estimates the value function $V_\phi(s)$ or $Q_\phi(s,a)$. The critic provides a low-variance estimate of the advantage, which guides the actor’s policy updates:

\begin{equation*}
\nabla_\theta J(\theta) \approx
\mathbb{E}
\left[
\nabla_\theta \log \pi_\theta(a \mid s)
\left(
Q_\phi(s,a) - V_\phi(s)
\right)
\right]
\end{equation*}

Several variants of AC have been developed to improve the learning process. Asynchronous Advantage Actor-Critic (A3C)~\cite{mnih2016asynchronous} uses multiple parallel environments with asynchronous updates, while Advantage Actor-Critic (A2C) is the synchronous version.  Other variants improve learning through different mechanisms, such as Soft Actor-Critic (SAC)~\cite{pmlr-v80-haarnoja18b}, an off-policy method that maximizes both expected return and policy entropy to encourage exploration. Together, these developments illustrate how the Actor-Critic framework can support different strategies for policy learning and exploration, making it a foundation for many modern DRL algorithms.

Network representation methods and reinforcement learning are jointly employed to address network science problems. As illustrated in Figure~\ref{fig: Generalmodel}, NRL encodes network structure and attributes into state representations, which the RL agent uses to select actions. The environment then provides rewards and updated states, enabling the agent to learn a policy that optimizes the task-specific objective through repeated interactions.

\section{Taxonomy and Comparative Analysis}
\label{sec:taxonomy}

\begin{figure*}[htbp!]
    \centering
    \includegraphics[width=1\textwidth]{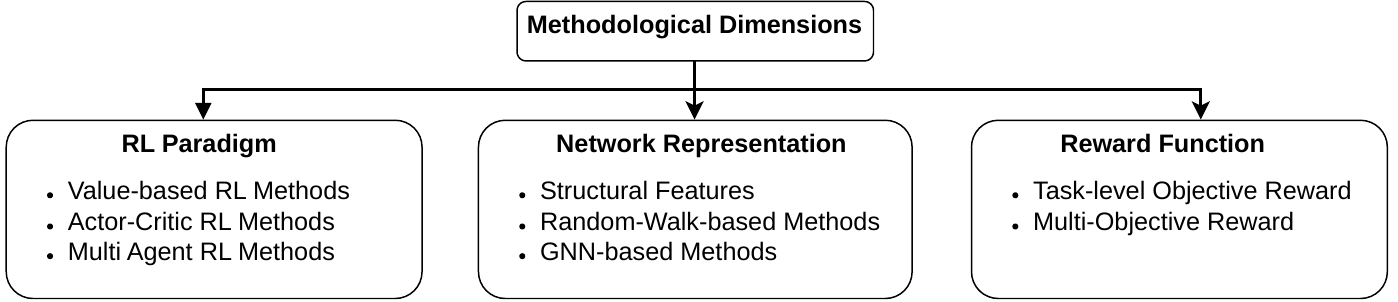}
    \caption{Overview of the taxonomy, comprising RL paradigms, network representation methods, and reward functions}
    \Description{taxonomy}
    \label{fig:tax}
\end{figure*}

This section presents a unified methodological taxonomy of RL-based approaches to network science problems. As illustrated in Figure~\ref{fig:tax}, the surveyed methods are classified along three dimensions: (i) the RL paradigm, (ii) the network representation method, and (iii) the reward function. This helps identify common patterns across different network science tasks and clarifies how RL is adapted to graph-structured environments. Building on this, Section~\ref{sec:methods} reviews existing approaches across application domains, including influence maximization, rumor blocking, opinion modeling, resource allocation, link prediction, community detection, and robustness.

\subsection{Reinforcement Learning-based approaches}
\label{subsec:rl_taxonomy}

The choice of the RL approach fundamentally influences how network science problems are formulated and solved. The surveyed literature primarily employs value-based reinforcement learning, actor-critic methods, and multi-agent reinforcement learning. These methods differ in how they represent policies, estimate future rewards, handle large action spaces, and scale to complex networked environments.

\subsubsection{Value-based Reinforcement Learning}

Value-based methods constitute the dominant paradigm in the surveyed literature, particularly for problems involving sequential decisions over discrete candidate actions. In influence maximization~\cite{piano, chen2022touplegdd, tian2020deep}, DQN and its variants are frequently employed to select influential seed nodes by estimating the long-term value of each candidate selection. Similar formulations appear in rumor blocking~\cite{jiang2023deep, kundu2024rumor}, where agents select interventions to limit misinformation propagation, and in network robustness~\cite{Fan2020}, where nodes are sequentially removed to disrupt connectivity. Value-based approaches are also employed in link prediction~\cite{10829721, 10530435} and community detection~\cite{8633948, 10697115}, where actions may correspond to selecting candidate links or modifying community assignments. Variants such as Double DQN and prioritized experience replay are used in several methods to improve value estimation or training efficiency. Although well-suited to discrete graph optimization, these methods become computationally expensive when the action space is large or when each action requires graph re-encoding or a diffusion simulation.

\subsubsection{Actor-Critic Methods}

Actor-critic methods become particularly attractive when network science tasks involve continuous actions, large action spaces, or multiple competing objectives. Within the surveyed literature, actor-critic frameworks are less common than DQN-based approaches but appear in influence maximization~\cite{wu2023gac} and rumor mitigation~\cite{tang2025stop, goindani2020social}, where actions may correspond to allocating budgets, incentives, or intervention intensity rather than simply selecting a single node. These methods enable more flexible optimization of complex objectives and can naturally handle continuous decision variables. Their primary limitation is increased training complexity and sensitivity to hyperparameter selection.

\subsubsection{Multi-Agent Reinforcement Learning}

Many real-world networks consist of multiple interacting entities that simultaneously make decisions, for example, social networks containing multiple communities. Such problems are naturally suited to Multi-Agent Reinforcement Learning (MARL). The surveyed literature primarily employs MARL in resource allocation~\cite{8633948, 8807386, agila2024resource}, where multiple agents coordinate or independently learn decisions related to communication resources and computational offloading. Similarly, community detection~\cite{9308197, 11383635} methods employ decentralized Q-learning or multi-agent DQN to learn community assignments and expansion strategies. It is also sometimes used in large-scale network optimization problems where the graph is  partitioned into communities or subgraphs~\cite{ou2025residual} and an RL agent is assigned to each region to improve scalability. Rather than learning a single policy over an enormous action space, agents learn localized policies while coordinating to achieve a global objective. However, MARL introduces additional challenges, including non-stationarity, coordination overhead, communication costs, and credit assignment among agents.

Across the surveyed applications, the choice of an RL paradigm is influenced more directly by the structure of the decision-making problem than by the application. Value-based methods are commonly used when decisions involve selecting nodes, links, or other discrete actions, while policy-gradient and actor-critic approaches provide alternative formulations for stochastic policies and resource-allocation or intervention decisions. Multi-agent approaches are particularly relevant when decisions are naturally distributed across multiple interacting entities, whereas hybrid methods integrate RL with established optimization procedures. These observations indicate that no single RL paradigm is universally preferable for network science problems. Instead, the suitability of an approach depends on the action-space structure, coordination requirements, reward computation cost, and computational resources available for training and inference.

\subsection{Network Representation}

\begin{figure*}[htbp!]
    \centering
    \includegraphics[width=1.0\textwidth]{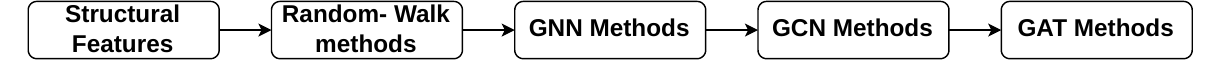}
    \caption{Evolution of Network Representation Methods }
    \Description{Evolution of Network Representation Methods}
    \label{fig:gnns}
\end{figure*}

Unlike traditional RL environments, where states can often be represented using low-dimensional feature vectors, network science problems operate on graph-structured data. Consequently, the effectiveness of an RL agent depends on its ability to construct meaningful representations of the underlying network. The surveyed literature reveals a clear evolution in graph representations from structural features to random walk-based embeddings to GNN-based embeddings. As illustrated in Fig.~\ref{fig:gnns}, this progression enables increasingly rich structural modeling and more effective task-specific learning. Recent methods increasingly employ GNNs that learn task-specific representations directly from graph topology and node attributes. However, each category presents distinct trade-offs among structural expressiveness, computational efficiency, and adaptability across network environments.

\subsubsection{Structural Features}

Manually engineered graph features to represent network states is one of the earliest trends in the surveyed literature. These methods rely on predefined structural features such as degree, PageRank, and community membership, rather than learning representations directly from graph topology. Such representations are employed in several surveyed methods, particularly in opinion shaping~\cite{zhang2025beyond}, and rumor blocking~\cite{zhong2025rumor} where network properties are used to characterize the environment or guide action selection. However, their ability to capture higher-order structural dependencies is limited, leading to increasing adoption of learned graph representations that generalize better across diverse tasks.

\subsubsection{Random-Walk based Network Embeddings}

Random-walk-based representations learn low-dimensional node embeddings by capturing structural relationships through graph traversal. Within the surveyed literature, random-walk-based embeddings are primarily used in influence maximization methods by combining Node2Vec~\cite{grover2016node2vec} embeddings with node activation states to represent the graphs, while other approaches~\cite{ghosh} integrate DeepWalk embeddings with GNN-based representations to support seed selection. In community detection~\cite{kdcq-qfww}, DeepWalk embeddings are combined with community-level representations to guide node assignments. Compared with Structural features, these representations provide richer structural information for RL-based decision-making, while maintaining relatively low computational complexity. However, since they are typically learned independently of the reinforcement learning objective, recent studies increasingly shift toward task-aware graph representations that are optimized jointly with policy learning.

\subsubsection{Graph Neural Network Representations}

GNNs are consistently observed across all the network science tasks in the surveyed literature. In particular, Structure2Vec-based architectures are frequently employed in influence maximization~\cite{piano, you2025influence} to generate node representations for evaluating candidate seed selections. Several approaches extend conventional graph encoding through specialized architectures,~\cite{chen2022touplegdd, wang2025dgn} to capture task-specific structural information. Other surveyed methods employ GCNs~\cite{wang2025faim, tang2025stop}, GraphSAGE~\cite{10697115, Fan2020}, graph attention mechanisms~\cite{halal2025topic}, and hypergraph-based neural networks~\cite{kundu2024rumor} to incorporate neighborhood relationships, node attributes, and higher-order structural information.

GNNs jointly learn graph representations along with RL policies; these methods capture richer structural information, incorporate node and edge attributes, and improve policy generalization, making GNNs the dominant representation paradigm in recent RL-based network science research. Furthermore, neighborhood aggregation and attention mechanisms enable GNN-based approaches to incorporate structural information beyond isolated node-level statistics. Nevertheless, the computational requirements of GNN-based representations depend on network size, neighborhood expansion, model architecture, and the frequency of graph updates. These factors may introduce additional training and inference costs, particularly for large-scale or dynamic networks.

The choice of NRL method in the surveyed literature reflects a trade-off between computational efficiency and the ability to capture task-relevant structural information. Structural features offer simplicity and interpretability, random-walk-based methods capture structural relationships in compact vector spaces, and GNN-based methods support more expressive, task-aware representations and are adopted across a broader range of network optimization problems. However, the increased complexity of the method does not inherently guarantee improved scalability or generalization. The choice of the approach depends not only on its ability to encode network structure but also on its computational cost, compatibility with the RL objective, and adaptability to changing network conditions.

\subsection{Reward Function}
\label{subsec:reward_taxonomy}

The reward serves as the primary mechanism for guiding the RL agent towards the desired behavior. In network science, rewards usually correspond to changes in a graph-level objective. If $F(S)$ denotes a network objective associated with a selected set of nodes $S$, a common reward form is the marginal gain:
\begin{equation}
r_t = F(S_t \cup {a_t}) - F(S_t).
\end{equation}
A similar trend can be observed across the surveyed network science applications, such as influence maximization and rumor blocking. For single-objective problems, the reward usually corresponds to the optimization target, such as maximizing influence spread~\cite{piano}, minimizing rumor propagation~\cite{kundu2024rumor}, or improving link prediction accuracy~\cite{speranskaya2022reinform}. In contrast, more complex formulations augment the reward with additional objective-specific terms. For instance, FAIM~\cite{wang2025faim} incorporates both influence gain and a fairness component to encourage equitable influence across groups; similarly, multi-objective formulations combine multiple reward components to simultaneously optimize competing objectives~\cite{kundu2024rumor, 8633948}. This highlights that reward engineering in RL-based network science is largely driven by the problem formulation, with the reward function closely mirroring the desired optimization objective(s).

\section{RL for Network Analysis}
\label{sec:methods}
This section discusses how Reinforcement Learning (RL) is applied to various network science problems, focusing on their problem formulations, graph representations, RL methods, reward designs, and evaluation settings.

\subsection{Influence Maximization}

Influence Maximization (IM) is a fundamental network science problem that aims to identify a set of $k$ seed nodes whose activation maximizes the expected information spread under a diffusion model such as the Independent Cascade (IC) or Linear Threshold (LT) model~\cite{imsurvey}. IM is used in multiple areas such as advertisement campaigns, viral online content, news propagation, and social intervention~\cite{stoica}. Under standard diffusion models such as IC and LT, the influence spread function is monotone and submodular, allowing greedy algorithms to provide approximation guarantees despite the NP-hardness of the problem. RL-based approaches typically formulate seed selection as a sequential decision-making problem, where nodes are selected iteratively based on the current state. Graph representation learning is often used to encode network structure into representations that can be processed by the RL agent~\cite{wang2021reinforcement, piano, chen2022touplegdd, halal2025topic}.

\subsubsection{Classical IM}

PIANO~\cite{piano} is a foundational RL-based approach to influence maximization that formulates seed selection as an MDP. The state encodes the current graph and selected seed set through graph embeddings; the action selects a node not already in the seed set; the reward is the marginal influence gain under the IC model. The key idea of the framework is to approximate the influence using a parameterized value function. Structure2Vec generates node embeddings that capture the network topology and current seed-selection state, which are integrated with a DQN to learn the state--action value function. It relies on training and target networks having similar topological characteristics, which may limit its generalization to structurally different networks.

LRLP~\cite{you2025influence} extends the above idea to heterogeneous and imbalanced networks. It employs Struc2Vec to capture structural similarities among nodes and uses the resulting embeddings as input to a DQN. Instead of starting with an empty replay buffer, LRLP initializes it with seed-selection trajectories derived from multiple centrality measures, providing useful prior experiences to accelerate learning. To further reduce computational cost, it approximates the influence spread when computing marginal rewards rather than relying on repeated Monte Carlo simulations. Although this reduces the training cost, its dependence on centrality-based prior knowledge makes its initialization quality sensitive to how well the chosen centrality measures represent influential nodes.

CoreQ~\cite{AHMAD2025125393} further targets scalability by using $K$-core decomposition and maximum-likelihood scoring to restrict seed selection to a small set of influential candidates and replaces costly Monte Carlo simulations with a one-hop proxy while a Q-learning agent selects seed nodes. However, limiting influence estimation to one-hop neighborhoods and assuming independence among node influence probabilities may overlook long-range and dependent diffusion effects in complex networks. To further improve generalization, BiGDN~\cite{zhu2025bigdn} combines a node encoder (NE) with a Q-network. The NE performs separate message passing over incoming and outgoing neighbors to learn direction- and influence-aware embeddings. Within the DDQN, combined-state convolutional layers incorporate the current seed-selection indicator $S_t(u)$ into bidirectional neighborhood aggregation, while multi-head attention combines representations across different neighborhood depths to mitigate over-smoothing and support sequential seed selection.

Prior DRL-based methods such as PIANO attempt to learn seed selection, but their cross-network generalization is limited because they train on subgraphs of the target network and then test on the same network. ToupleGDD~\cite{chen2022touplegdd} is proposed to overcome these limitations by learning a more diffusion-aware representation. It combines three coupled GNNs with DDQN to estimate marginal influence gain without repeated Monte Carlo-based greedy evaluation. The framework models node activation using three interacting factors: its current activation state (State GNN), the influence ability of its in-neighbors (Source GNN), and its own susceptibility to being activated (Target GNN). As these three GNNs are coupled, the model can represent the cascading effect of information diffusion more explicitly. Although ToupleGDD is stronger, its architecture is more complex and incurs higher computational cost. DGN \cite{wang2025dgn} tackles the above concerns by integrating dual coupled GNNs (DoubleGNN) with DQN, where each node embedding is decomposed into two components: the influence ability $s_u$ and the susceptibility $t_u$. Further, to improve the stability of the learned policy, MaDGNN~\cite{yang2026deep} combines a cascade-aware GNN with Munchausen DQN (M-DQN)~\cite{NEURIPS2020_2c6a0bae} rather than DDQN, which augments the reward with a log-policy term $\alpha\log\pi(a_t|s_t)$ and incorporates entropy regularization into the bootstrap target.

\subsubsection{Group Influence Maximization (GIM)}
It focuses on groups of nodes rather than individual nodes. In GIM, a group $M_i \subseteq V$ is considered activated when at least a fraction $\beta$ of its members become active under the diffusion process. Thus, the objective is to select seeds that maximize the number of activated groups rather than the number of activated users. Since the GIM objective is neither submodular nor supermodular, classical influence maximization techniques are not directly applicable. To address this challenge, GIMDRL~\cite{ghosh} formulates GIM as an MDP where the reward is the approximation of the marginal group activation gain. Similar to ToupleGDD~\cite{chen2022touplegdd}, it integrates a Collaborative GNN (CoGNN) with DDQN. The CoGNN consists of three coupled GNNs that model each node’s activation state, influence capacity, and susceptibility to influence. It relies on predefined groups and an approximate influence-based reward, which may limit generalizability.

\subsubsection{IM in Dynamic  and Temporal Graphs}
The methods discussed so far focus on static graphs and known activation probabilities. We next examine RL approaches for IM in dynamic networks where both the network topology and edge activation probabilities evolve over time. DOIM-DQN~\cite{song2025online} considers a sequence of dynamic networks $\{G_1, G_2, \ldots, G_T\}$, where at each time step a seed set $S_t$ is selected, and influence propagates continuously across snapshots. The objective is to maximize the cumulative influence spread over time by adapting seed selection strategies based on feedback from previous rounds. The state represents the sequence of nodes selected so far, and rewards capture the marginal gain in influence spread. DQN estimates Q-values using temporal node embeddings generated by DynamicTriad.

A complementary direction is explored by Dizaji et al.~\cite{dizaji2024influence}, who combine incremental and transfer learning to adapt IM policies across evolving graph snapshots. Structure2Vec-style embeddings incorporate edge propagation probabilities and are used by a DDQN agent, with the number of newly activated nodes serving as the immediate reward. To reduce catastrophic forgetting, the framework employs Elastic Weight Consolidation (EWC), Synaptic Intelligence (SI), rehearsal-based replay, and parameter transfer across successive snapshots. EWC and SI constrain changes to parameters important for previously learned snapshots; rehearsal reuses earlier experiences, while transfer learning initializes learning on a new network from previously learned parameters.

Further, TempRL-IM~\cite{wang2026temporal}  
accounts for continuously evolving interactions rather than relying on discrete graph snapshots. It combines a Continuous-Time Graph Neural Network (CTGNN) with DDQN. The state comprises the CTGNN embeddings, temporal memories, selected-seed indicators, and normalized observation time, while the reward is the marginal influence gain. CTGNN processes interactions continuously in chronological order, maintaining a temporal memory $(m_v(t))$ for each node, which is updated through event-driven messages and GRUs, while temporal attention $\alpha(t)$ aggregates recent neighboring memories to obtain the final embedding:
\begin{equation*}
h_v(t)=\mathrm{MLP}_h\!\left[
m_v(t)\,\Vert\!
\sum_{w\in\mathcal{N}^{(\Delta)}_v(t)}
\alpha_{vw}(t)m_w(t)
\right],
\end{equation*}
These embeddings capture both evolving structural information and the temporal relevance of recent interactions while preserving temporal causality. Although these methods progressively improve adaptation to evolving networks, they still depend on simplified diffusion assumptions and incur additional computational overhead for learning or updating representations as the network evolves, which may limit their applicability to large-scale, rapidly changing real-world networks.

\subsubsection{Contingency-aware IM} Until now, we have discussed the RL methods used to solve the traditional IM problem. Now, we discuss how RL can address IM settings in which seed participation is uncertain. Traditional IM problems assume that if a seed node is selected, it always participates. However, these assumptions may not hold in real-world scenarios; e.g., people might only be willing to participate in spreading awareness of disease prevention if they receive some incentives. Contingency-aware Influence Maximization is a variant of the IM problem where the willingness of the selected seed nodes to participate is uncertain.

RL4IM~\cite{chen2021contingency} formulates it as a sequential decision-making process in which seed selection occurs over multiple rounds; in each round, $B$ nodes are selected and activated with probability $q$, and participation is revealed at the round's end. The state captures both selected nodes and their participation status. It combines S2V with DQN to estimate Q-values. The authors introduce two techniques to solve the problem more efficiently: (i) a state-abstraction technique that compresses sparse state representations by weighting uncertain nodes according to participation probability, and (ii) a surrogate reward based on the submodularity of the influence function to avoid evaluating the exponentially many possible participation outcomes.

Further, GraMeR~\cite{MUNIKOTI2024104900} considers nodes that activate either intrinsically or through neighboring influence. It formulates AIM as a multi-objective problem that balances intrinsic activation probability and marginal influence spread. A GraphSAGE-based classifier first filters promising candidate nodes, and a DDQN agent then selects seeds by combining Q-values for the two objectives. GraMeR also incorporates graph-level embeddings and trains across different graph families to improve generalization to unseen networks. RL4IM assumes a known and uniform willingness probability across nodes, while GraMeR requires intrinsic and influence activation probabilities, which may be difficult to estimate accurately in real-world networks.

\subsubsection{Topic-aware IM}
It extends the classical IM problem by incorporating topic-dependent user preferences and diffusion dynamics, aiming to select seed nodes that maximize influence for a specific topic rather than overall spread \cite{panchendrarajan2023topic}. For example, users interested in a topic are more likely to be activated and influence others with similar interests. To model topic-aware diffusion, Tian et al. \cite{tian2020deep} extend the IC/LT models and define propagation probability between users $u$ and $v$ as:
\begin{equation*}
p_{uv} = \frac{\gamma_1 w_{uv} + \gamma_2 \text{sim}(u,v) + \gamma_3 B_v}{3}
\end{equation*}
where $w_{uv}$ represents interaction strength, sim$(u,v)$ denotes cosine similarity between user topic profiles, and $B_v$ captures the relevance of user $v$ to the query topics. The authors introduce Diffusion2Vec, which jointly captures node attributes, neighborhood information, and topic-aware propagation probabilities, and is trained with prioritized DDQN to estimate marginal topic-aware influence gain.  

Later, TIM-GNN~\cite{halal2025topic} extends the S2V-DQN framework by incorporating graph attention to estimate each neighbor’s importance during aggregation. These embeddings are used to train a prioritized Double DQN, where the reward corresponds to marginal topic-aware spread. It learns a predictive model to estimate the marginal influence gain, to avoid expensive Monte Carlo simulations. The propagation probability under topic vector $\vec{\gamma}$ is computed using the topic-aware IC model as: 
\begin{equation*}
    p_{u,v}(\vec{\gamma}) = \langle p_{u,v}, \vec{\gamma} \rangle = p_{u,v}^{\top}\vec{\gamma}.
\end{equation*}

\subsubsection{Evolutionary RL-based IM}
EDRL-IM~\cite{ma2022influence} combines DRL and evolutionary algorithms (EA) to improve exploration and optimization. Instead of directly searching for the best seed set, EDRL-IM transforms the problem into optimizing the weights of a DQN by using EA for better neural network parameters. Node embeddings are obtained using the LINE embedding method, which preserves both first-order and second-order network proximity. It maintains multiple DQN models and evolves their parameters through selection, crossover, and mutation. The EA facilitates exploration, while RL refines promising individuals through exploitation. RLEA-IM~\cite{huang2024solving} extends this approach by adopting a DDQN architecture.

\subsubsection{Budgeted IM}
It extends the classical IM by incorporating heterogeneous selection costs for candidate seed nodes. Instead of selecting a fixed number of seeds, each node $u$ is associated with a cost $c(u) = \lambda(d_u)$, where $\lambda$ is a hyperparameter and $d_u$ is the degree of node $u$, and the goal is to maximize the total influence spread under a limited budget $B$. Formally, the problem is defined as: 
\begin{equation*}
    \max_{S \subseteq V} \sigma(S), 
\quad \text{s.t.} \quad 
\sum_{u \in S} c(u) \le B,
\end{equation*}
This formulation captures practical scenarios where influential users require different incentives or costs, such as marketing campaigns with varying advertisement expenses. RGRL~\cite{ou2025residual} partitions the network into dense subgraphs based on communities and allocates the seed budget among them using Bayesian optimization based on their estimated marginal influence. Within each subgraph, an agent operates under a local MDP, where the state encodes node features and remaining budget, and rewards are defined as the influence spread. A residual GNN based on Graph Transformer Networks generates node representations, while each agent learns a local Q-function. A global mixing network aggregates these local Q-values into a joint Q-function~\cite{JMLR:v21:20-081} to ensure coordinated optimization across subgraphs. Additionally, boundary nodes connecting different communities are explicitly re-evaluated based on their marginal contribution to global influence.

\subsubsection{IM in Hypergraphs}

Unlike traditional IM that assumes pairwise connections in graphs, hypergraphs capture higher-order interactions by allowing a hyperedge to connect multiple nodes. Heterogeneous hypergraphs further associate nodes and hyperedges with different semantic types, such as topics, groups, or activities. Influence propagation in such networks therefore depends not only on node connectivity but also on higher-order interactions and hyperedge types. HIMH-DRL~\cite{sun2025deep} is a DQN-based architecture that proposes a type-aware diffusion model (HLabel-LT) where node activation depends on influence aggregated from heterogeneous hyperedges. The influence received by node $v$ is defined as:
\begin{equation*}
    F(v) = \sum_{e \in E_v} w(e,v) \cdot \mathrm{factor}(L_e, L_v)
\end{equation*}
where $L_e$ and $L_v$ denote hyperedge and node types respectively, and $w(e,v)$ is the weight of node $v$ inside hyperedge $e$. A node becomes active when $F(v) \ge t(v)$ where $t(v)$ is the activation threshold. HLabelWalk generates type-aware node-hyperedge walk sequences, whose representations are subsequently processed by HyperVec to capture higher-order structural and heterogeneous information. Similarly, IMH-DRL~\cite{wu2023modeling} introduces the Crowd-LT diffusion model and HyperVec embedding method and combines them with a DQN agent.

HEDRL-IM~\cite{xu2025influence} extends this line of work by incorporating EA. To preserve higher-order structure, it represents the hypergraph using NHNE~\cite{10.1145/3388924}. Since the hypergraph LT process produces sparse rewards, a dynamic estimated influence feature $Z=[z_i]$ is introduced, where $z_i$ measures the number of incident hyperedges that would satisfy their activation thresholds after adding node $v_i$. Together with the NHNE representation and a binary seed-selection indicator $O$, this information forms the RL state, while the reward is marginal influence gain. Rather than optimizing a single DQN solely through gradient descent, it maintains a population of DQN policies and uses EAs to find the best-performing DQN parameters. Further, to reduce the high cost of repeatedly evaluating candidate policies, the framework reuses the previous node and hyperedge activation state when a new seed is added instead of restarting LT propagation from scratch.

\subsubsection{Fairness-aware IM}
Traditional IM focuses solely on maximizing total spread, which often results in dominant communities receiving most of the influence while minority or underrepresented groups remain underserved. To address this issue, fairness-aware IM incorporates group-level equity constraints, with the objective of balancing influence across predefined groups while maintaining a high overall spread. DQ4FairIM~\cite{saxena2026dq4fairim} adopts group fairness using the maximin criterion $f(G,S)=\min_{C_i\in\mathcal{C}}\sigma_{C_i}(G,S),$ where $\sigma_{C_i}(G,S)$ is the fraction of community $C_i$ reached from seed set $S$. It employs Structure2Vec to generate the embeddings. The learned node embeddings are used by a DQN agent to select the seed nodes. It formulates seed selection as a sequential MDP where the state indicates the currently selected seeds and the reward is the linear combination of influence and fairness, where $\phi$ controls the fairness--outreach trade-off.
\begin{equation*}
R(G,S)=\sigma(G,S)+\phi f(G,S),
\end{equation*}

FAIM-RL~\cite{wang2025faim} adopts an equity-based group fairness notion, requiring each demographic group to receive influence proportional to its size. For groups $V_1,\dots,V_m$, fairness is defined as $\frac{IG(S, V_i)}{|V_i|} = \frac{IG(S, V_j)}{|V_j|}, \quad \forall i, j \in [m]$. Unlike traditional IM, which selects all seeds in a non-adaptive manner (they choose all $k$ seeds before observing diffusion), FAIM-RL divides the seed budget $k$ into $B = \left\lceil \frac{k}{r} \right\rceil$ batches of size r, allowing each batch to be selected based on the diffusion observed from previous batches. The objective, subject to the above fairness constraint, is:
\begin{equation*}
    \max_{S_1, \ldots, S_B} I'\!\left(\bigcup_{b=1}^{B} S_b,\; V\right)
\end{equation*}

FAIM-RL first computes influence-aware node embeddings using an Influence-based Lightweight GCN (IL-GCN) that captures both structural importance and diffusion, and employs DQN to select seed nodes. The state $S$ is represented by the current graph adjacency matrix after removing previously activated nodes, enabling adaptive decision-making across multiple batches, and the reward function combines both influence and fairness.

\subsubsection{Balanced IM}

It promotes diversified information exposure among competing entities rather than maximizing the spread of a single entity. Given two entities (e.g., opposing opinions), the goal is to select a seed set $S$ such that the number of users simultaneously activated to both entities is maximized. This is typically modeled by defining a balanced exposure score for node $u$ as: $D_u(i,j) = 1 - \lvert p_{u_i} - p_{u_j} \rvert$, where $ p_{u_i}$ and $ p_{u_j}$ denote the probabilities that node $u$ is influenced by entities $i$ and $j$. BIM-DRL~\cite{yang2024balanced} uses the Struct2Vec-DDQN architecture and models user preference correlations using historical interaction sequences. A Bi-LSTM estimates each user’s likelihood of being influenced by either entity, from which a balanced exposure score is derived. These scores are then incorporated into a balanced propagation probability ($p_{u,v}^{*}$), which modifies edge influence weights $w$ so that nodes with balanced preferences contribute more to diffusion.
\begin{equation*}
p_{u,v}^{*} = w(u,v)\left(1 - \left| 
\frac{p(o_i \mid h)}{p(o_i)} - \frac{p(o_j \mid h)}{p(o_j)}
\right|\right)
\end{equation*}

\subsubsection{Competitive IM} 
Ali et al.~\cite{ali2018boosting, ali2022leveraging} study this problem in multi-round social-network campaigns, where multiple parties with limited budgets repeatedly select seed nodes and compete to maximize their final influence. The method builds on the Seed Combination and Seed Selection (SCSS) framework employing Nested Q-learning (NSQ) under the Competitive Linear Threshold (CLT) diffusion model. An outer Q-table distributes the budget across propagation rounds, while an inner Q-table selects among influence-maximization strategies. The reward is delayed until the final propagation round so that the learned policy jointly optimizes budget-allocation and seed-selection strategy. To avoid retraining the NSQ policy from scratch whenever the network or agent settings change, the authors introduce transfer learning. Network-dependent state features are normalized and discretized so that structurally analogous states in source and target networks map to common Q-table states. DRL-EMB~\cite{ali2021nedrl} extends the problem to evolving networks by modeling the network as a sequence of time-stamped graphs and introduces a Transient Competitive Linear Threshold (TCLT) model in which competitive diffusion and network evolution proceed in parallel. Node2vec embeddings from each snapshot are combined with node activation states, while a DQN agent selects an IM strategy at each round to maximize final influence under competition and budget constraints. However, these approaches select from seed-selection strategies rather than directly learning which nodes to choose, which can restrict the policy to the quality of the available heuristics.

\afterpage{
\begin{landscape}

\renewcommand{\arraystretch}{1}
\setlength{\tabcolsep}{2.5pt}

\begin{longtable}{
>{\raggedright\arraybackslash}p{0.8cm}
>{\raggedright\arraybackslash}p{1.9cm}
>{\raggedright\arraybackslash}p{3cm}
>{\raggedright\arraybackslash}p{2.8cm}
>{\raggedright\arraybackslash}p{10.3cm}
}

\caption{Comparison of RL approaches for influence maximization, highlighting the RL method used, network representations, reward formulations, and evaluation baselines, where MIG denotes Marginal Influence Gain.}
\label{tab: tab1}\\

\toprule
\textbf{Paper} &
\textbf{RL Method} &
\textbf{Network Representation} &
\textbf{Reward} &
\textbf{Baselines} \\
\midrule
\endfirsthead

\multicolumn{5}{c}{\textit{Table \thetable\ continued from previous page}}\\
\toprule
\textbf{Paper} &
\textbf{RL Method} &
\textbf{NRL} &
\textbf{Reward} &
\textbf{Baselines} \\
\midrule
\endhead

\midrule
\multicolumn{5}{r}{\textit{Continued on next page}}\\
\endfoot

\bottomrule
\endlastfoot

\cite{piano}
& DQN
& Structure2Vec
& MIG
& IMM, SSA, GCOMB \\

\cite{you2025influence}
& DQN
& Structure2Vec
& MIG
& Degree, Betweenness, Closeness, Eigenvector Centrality, PageRank, TSIFIM, PG, AC , LRL  \\

\cite{ma2022influence}
& DQN 
& LINE
& MIG
& Degree, CELF, CI, S2V-DQN, FINDER, MA-IMmulti, CMA-IM \\

\cite{chen2022touplegdd}
& DDQN
& ToupleGNN
& MIG
& IMM, OPIM-C, S2V-DQN, GCOMB, PIANO \\

\cite{wang2025dgn}
& DQN
& DoubleGNN
& MIG
& IMM, S2V-DQN, GCOMB, PIANO, ToupleGDD \\

\cite{ghosh}
& DDQN
& DeepWalk + CoGNN
& MIG in group
& Greedy, Maximum Coverage, Maximum Outdegree \\

\cite{song2025online}
& DQN
& DynamicTriad
& MIG
& Greedy, LDAG, PageRank \\

\cite{chen2021contingency}
& Q-Learning
& S2V
& MIG
& CHANGE, S2V-DQN-IM, Random \\

\cite{tian2020deep}
& PER-DDQN
& Diffusion2Vec
& MIG per topic
& WRIS, IRR \\

\cite{halal2025topic}
& PER-DDQN
& GAT + Struct2Vec
& Topic-aware MIG
& IMM, INFLEX, ToupleGDD, GCOMB, DeepIM, MaxDegree, MaxOutWeight, Random, S2V-DQN \\

\cite{sun2025deep}
& DQN
& HLabelWalk 
& MIG
& Highest Hyper Degree, RIS, Hyper-IMRank, HCI-1 \&2, HADP, HSDP, Entropy \\

\cite{yang2024balanced}
& DQN
& Struct2Vec
& Balanced MIG
& IMM, SSA, TCEM, TDEM, S2V-DQN, ToupleGDD \\

\cite{wang2025faim}
& DDQN
& IL-GCN
& Influence + Fairness
& IMM, PIANO, EPIC, UpLift, FIMM \\

\cite{ou2025residual}
& Q-Mix
& Residual GTN
& MIG
& Centrality, CELF, GCOMB, ToupleGDD, RNN-based RL \\

\cite{AHMAD2025125393}
& Q-learning
& N/A
& Proxy-based MIG
& S2V-DQN, ToupleGDD, Pun, CSP, DC, KC, IKS, SubSIM, EnRenew \\

\cite{zhu2025bigdn}
& DDQN
& Bidirectional GNN
& MIG
& IMM, S2V-DQN, ToupleGDD \\

\cite{yang2026deep}
& M-DQN 
& GraphSAGE +  GNN
& MIG
& ToupleGDD, S2V-DQN, CELF-deepis, IMM \\

\cite{dizaji2024influence}
& DDQL
& RNN
& Immediate gain
& Degree and its varients, RIS \\

\cite{wang2026temporal}
& DDQN
& CTGNN
& Temporal MIG
& IMM, CELF, Temporal Greedy \& Centrality, PIANO, TupleGDD, BiGDN \\

\cite{MUNIKOTI2024104900}
& Meta-DDQN
& GraphSAGE
& MIG 
& MGHC, MS2V-DQN \\

\cite{huang2024solving}
& DDQN + EA
& LINE/SDNE
& MIG
& Degree, GA, MA, EDRL-IM \\

\cite{xu2025influence}
& DQN + EA
& NHNE
& MIG
& CELF, HD, HHD, HADP, DynamicGreedy, MA-IMmulti, S2V-DQN, EDRL-IM, DeepIM, ToupleGDD \\

\cite{saxena2026dq4fairim}
& DQN
& Structure2Vec
& MIG + Maximin 
& CELF, Degree, PageRank, PIANO, Parity, Fair PageRank, CrossWalk, CEA \\

\cite{ali2022leveraging,ali2018boosting}
& NSQ 
& N/A
& Final activation
& NSQ-B, NSQ(FB), NSQ(CEL) \\

\cite{ali2021nedrl}
& DQN
& Node2Vec
& Final Influence
& DRL-HCF, Degree, Weight, PageRank, Random \\

\cite{wu2023gac}
& Actor-Critic
& GraphSAGE
& Influence and budget utilization
& No Incentive, Uniform Allocation, DGIA-IPE,
DBP-UCB, K-MAB \\
\end{longtable}

\end{landscape}
}

\subsubsection{User Incentivization}

User incentivization refers to encouraging users to adopt a desired behavior (e.g., purchasing a product, sharing information, or engaging with content) by offering incentives such as rewards, discounts, or payments. Unlike traditional approaches that incentivize users independently, user incentivization in networks considers social influence, where incentivized users can influence their neighbors to adopt the target behavior. The objective is to strategically allocate a limited budget over time to maximize overall adoption. GAC~\cite{wu2023gac} addresses user incentivization in unknown social networks by modeling each user's behavior as: $b_{v_i,t} = \arg\max_{z_m \in Z} u_t(v_i, z_m)$, where $z_m$ denotes the behavior and the utility is:
\begin{equation*}
    u_t(v_i, z_m) =
\begin{cases}
p_{v_i,z_m} + k_t(v_i, z_m) + o_{v_i,t}, & z_m = z^{*}, \\
p_{v_i,z_m} + k_t(v_i, z_m), & \text{otherwise}.
\end{cases}
\end{equation*}
 where $p_{v_i,z_m}$ is the user preference, $o_{v_i,t}$ is the incentive received, and $k_t(v_i, z_m)$ is the influence from the neighbors. It is formulated as an MDP, where the state consists of the in-adjacency matrix, out-adjacency matrix, and user feature matrix, while the continuous action specifies the incentives allocated to all users. GraphSAGE and DIFFPOOL are used to learn embeddings that are used by a deterministic actor with twin critics to learn the incentive-allocation policy. The reward aggregates node-level incentives as: $R_t = \sum_{v_i} r_{v_i,t}$, where the intermediate reward prioritizes influential users and efficient budget utilization:
\begin{equation*}
    r_{v_i,t} =
\alpha \left(
1 + \frac{|N_{v_i}^{out}| - |N_{v_i}^{in}|}{|V|}
\right)
+ \frac{\alpha + 1}{2} \cdot \frac{B - o_{v_i,t}}{B}.
\end{equation*}

\subsection{Influence Minimization (Influence Blocking)}

This section discusses various RL-based approaches to influence minimization, with the objective of limiting the spread of undesirable information, such as rumors, fake news, or misinformation. Typically, the problem assumes that a rumor starts from a set of source nodes and propagates according to a diffusion model such as IC or LT. The objective is to select a set of blocking or counter-seed nodes that either prevent rumor propagation~\cite{jiang2023deep, hasan2025multiple} or promote competing information~\cite{he2022reinforcement, goindani2020social}. It is particularly important in applications such as misinformation containment, epidemic control, and malicious campaign mitigation. Formally, if $S_r$ denotes rumor seeds and $S$ is the selected blocking nodes, the goal is to minimize the expected number of nodes influenced by the rumor:

\begin{equation*}
    \min_{S \subseteq V,\; |S| \le k} \sigma_r(S_r \mid S),
\end{equation*}

\subsubsection{Blocking Rumor Propagation}

RLDB~\cite{jiang2023deep} sequentially selects blocking nodes to reduce rumor spread under a Dynamic Rumor Propagation Model (DRPM) based on the IC mechanism. Nodes are categorized as uninfected, infected, or activated, and newly activated nodes receive one opportunity to influence their inactive neighbors. The time-dependent propagation probability is defined as: 
\begin{equation*}
    p_{uv}^{t} =
\frac{\alpha_{t-1}\log(1 + OUT(u))}
{\alpha_{t-1}\log(1 + OUT(u)) + (1 - \alpha_{t-1})\log(1 + IN(v))}
\end{equation*}
where $OUT(u)$, $IN(u)$ denote the out-degree and in-degree of nodes, respectively. To capture rumor popularity over time, $\alpha_t$ is dynamically updated according to the current rumor diffusion state. RLDB models it as an MDP and employs DQN to learn a blocking policy, where the state represents the current rumor diffusion status, the action selects blocker nodes, and the reward is defined as the negative number of newly activated rumor nodes.

Further, Multiple-Q-DQN~\cite{hasan2025multiple} selects two blocker nodes simultaneously at each time step to suppress rumor diffusion as early as possible.  It first detects communities using the LO-WT algorithm and models rumor propagation through an extended IC model. It is formulated as an MDP, where the state captures infection status and candidate nodes, while the action selects two nodes with the highest Q-values from a single DQN. Here, $R(b_t^{1})$ and $R(b_t^{2})$ are the rewards of the two nodes selected that incorporate community PageRank, betweenness centrality, infected-neighbor count, and a topology factor to prioritize both influential local hubs and bridge nodes. The total reward is computed as $R_{\text{total}} = \frac{R(b_t^{1}) + R(b_t^{2})}{2}$. It restricts simultaneous intervention to two blockers and relies heavily on structural measures for reward shaping.

\subsubsection{Promoting True Information}

CCSQ~\cite{he2022reinforcement} selects positive seeds to minimize the rumor under a Multistage Competitive Linear Threshold model. It first partitions the network using BGLL community detection and identifies candidate seed nodes using a one-hop potential influence measure. Q-learning then adaptively chooses degree, random, subgreedy, and mixstrategy methods based on the current activation state, and receives a reward of $\pm1$ when a positive node or rumor node activates an inactive node. It restricts the RL agent to a small set of predefined seed-selection strategies and relies on one-hop information for candidate screening, limiting its ability to learn richer intervention policies. Other approaches incentivize users to share true news~\cite{goindani2020social}, thereby increasing exposure to true news among users affected by fake news. It is formulated as an MDP and optimized using A2C, where the state $s_k = (z_k, \nu_k)$ consists of the number of fake $z_k^{T}$ and true news $z_k^{F}$ events, and user feedback $\nu_k$ (e.g., likes). The action is allocating incentives to users under a budget constraint. The reward is designed to maximize exposure to true news among users exposed to fake news. The reward is defined as $R_{k} = \frac{1}{N} (z_{k}^{T})^{T} A^{T} A z_{k}^{F}$ that encourages alignment between fake and true news exposure. Fake and true news diffusion is modeled using a multivariate Hawkes process that captures self-excitation and peer influence in temporal information propagation.

\subsubsection{Rumor Spread and Transmission-Speed Minimization}
Existing rumor blocking methods only minimize rumor spread, but do not explicitly optimize transmission time. RLGC~\cite{tang2025stop} addresses this issue by formulating it as selecting counter-rumor seeds $S_c$ that jointly minimize rumor spread and propagation time:
\begin{equation*}
    \min F(S_C) = \left[\|R(S_C)\|,\, T(S_C, S_R)\right]
\quad
\text{s.t. } S_C \cap S_R = \varnothing,\;1 \le |S_C| \le k.
\end{equation*}
where $S_R$ is the rumor seed set, and $T(S_C, S_R)$ is the rumor containment time. The authors introduce a continuous-time competitive cascade (CTCC) model where rumor and counter-rumor propagate with transmission delays. RLGC integrates GCNs with A2C and formulates it as an MDP where the state is represented using graph structure and node features. The action corresponds to selecting counter-rumor seed nodes, and a multiobjective reward is designed to balance rumor reduction and containment speed. The spread-based reward is defined as: $R[0] = \ln(|C|) - \ln(|R|)$ and the time-based reward is: $R[1] = \frac{1}{T(S_C, S_R)}$. These two rewards are combined using a thresholding function: $f(\bar{R}(s,a)) =
\begin{cases}
R[0], & R[1] \ge \mu, \\
0, & \text{otherwise}.
\end{cases}$, where $\mu$ is the time threshold. RLGC threshold-based reward prioritization depends on a predefined threshold $\mu$, making the learned trade-off sensitive to this parameter.

\subsubsection{Uncertainty in Rumor blocking}
Traditional Rumor-blocking methods assume that the rumor sources are known a priori, but that is not always the case. G-IRL~\cite{he2026uncertainty} addresses this problem by considering only a set of suspicious nodes $D \subseteq V$ with probabilities $p(v)$. The objective is to select a counter-rumor seed set $S_C$ to minimize the number of nodes influenced by rumors. It uses a GCN to encode the graph adjacency matrix $M$ and node feature matrix $X$ into a state representation, while actions select multiple counter-rumor seeds. It uses inverse RL, instead of manually defining rewards under uncertainty. Expert trajectories $\tau = [s_1, a_1, \ldots, s_n, a_n]$ are generated offline using algorithms with known rumor sources. A generator learns the seed-selection policy, while an adversarially trained discriminator distinguishes generated actions from expert actions and provides an implicit reward: $u_t = \ln D(s_t, a_t; \phi)$. G-IRL depends on expert demonstrations generated with known rumor sources, making its performance sensitive to the quality of the expert policy. Moreover, its experiments construct suspicious nodes using high-degree nodes and mostly synthetic probability assignments, which may not fully capture the uncertainty produced by real rumor-detection systems.

\subsubsection{Rumor Blocking in Hypergraphs}

RCDRL-H~\cite{kundu2024rumor} addresses rumor containment in hypergraphs by sequentially selecting $k$ protector nodes to maximize the expected number of users protected. It combines DQN with hyper-structure2vec (a hypergraph extension of Structure2Vec) architecture, which aggregates information from incident hyperedges, hyperedge weights, and node states to indicate whether each node is a rumor source, selected protector, or unselected candidate. The state corresponds to the current protector set, the action selects a protector node, and the reward is the marginal gain in rumor containment. Further, to reduce computational overhead, the framework replaces Monte Carlo simulation–based reward computation with a probabilistic rumor containment estimation function that iteratively computes rumor and truth activation probabilities for each node.

\subsubsection{Rumor Blocking in Multi-Layer Diffusion}
Rumor propagation can also involve interactions across multiple interconnected layers of a social system. To capture such interactions, an RL-based approach~\cite{zhong2025rumor} introduces the three-layer SICR-3M3W diffusion model consisting of media (susceptible(S), refuting, or immune(R)), individuals (susceptible, infected(I), counter-rumor(C), immune), and social bots (inactive, active, immune). Rumors spread within and across these layers through individual transmission, bot amplification, and refutation mechanisms. The rumor propagation dynamics of infected individuals are modeled as:
\begin{equation*}
    dI(t) = \left[\alpha S(t)I(t) + \varepsilon S(t)W_2(t) - u_1(t)I(t)C(t) 
- u_2(t)I(t)M_2(t) - u_3(t)I(t) - \mu I(t)\right] dt + \sigma I(t)\, dB(t),
\end{equation*}
where $u_1(t)$, $u_2(t)$, and $u_3(t)$ represent individual-guided refutation, media-guided refutation, and blocking, respectively, while $\sigma I(t)dB(t)$ captures stochastic disturbances. The objective is to jointly minimize rumor propagation and the cost of these control strategies:

\begin{equation*}
    J(u_1, u_2, u_3) =
\mathbb{E}\!\left[
\int_{0}^{t_f}
\left(
A' I(t)
+ \frac{B_1}{2} u_1^2(t)
+ \frac{B_2}{2} u_2^2(t)
+ \frac{B_3}{2} u_3^2(t)
\right) dt
\right].
\end{equation*}
where $A'$ and $B_i$ control the relative costs of rumor spread and intervention. This model-free control problem is solved using PPO, where the state is represented as the proportions of all nodes across layers: $s_t = \{M_1, M_2, M_3, S, I, C, R, W_1, W_2, W_3\}$, the action space is the control variables, while the reward function balances rumor suppression and control cost.

\renewcommand{\arraystretch}{1.2}
\setlength{\tabcolsep}{3pt}

\begin{table*}[!t]
\centering
\caption{Comparison of RL approaches for rumor blocking and opinion shaping, highlighting the RL method used, network representations, reward formulations, and evaluation baselines.}
\label{tab:table2}

\begin{tabular}{
>{\raggedright\arraybackslash}p{0.8cm}
>{\raggedright\arraybackslash}p{1.9cm}
>{\raggedright\arraybackslash}p{2.2cm}
>{\raggedright\arraybackslash}p{2.5cm}
>{\raggedright\arraybackslash}p{7.0cm}
}

\toprule
\textbf{Paper} &
\textbf{RL Method} &
\textbf{Network Representation} &
\textbf{Reward} &
\textbf{Baselines} \\
\midrule

\multicolumn{5}{c}{\textbf{Rumor Blocking}}\\
\midrule

\cite{jiang2023deep}
& DQN
& N/A
& Negative rumor-activated nodes
& Random, Out-degree, Betweenness centrality, PageRank \\

\cite{hasan2025multiple}
& Multi-Q-DQN
& N/A
& Topology-aware centrality reward
& PageRank, Betweenness centrality, RO-DQN, RLDB,
centrality heuristics \\

\cite{he2022reinforcement}
& Q-Learning
& N/A
& $\pm 1$
& Unblocking Random, RIS, CDIM, Degree,
Subgreedy, Mixstrategy \\

\cite{goindani2020social}
& A2C
& Adjacency Matrix
& Exposure alignment
& Vanilla MHP, Exposure-based policy, Degree,
Closeness, Average allocation, Random \\

\cite{tang2025stop}
& A2C
& GCN
& Rumor spread + transmission time
& PageRank, Betweenness, RO-DQN, RLDB,
centrality heuristics \\

\cite{he2026uncertainty}
& Inverse RL
& GCN
& Adversarial
& DMOG, ContrId, ToupleGDD, TCQ, Greedy expert \\

\cite{kundu2024rumor}
& DQN
& Hyper-Structure2Vec
& Marginal gain in rumor containment
& RCDRL-H-MC, RCDRL-H-p, RCDRL,
Graph-based DRL without hyperedges,
Greedy, Greedy protector \\

\cite{zhong2025rumor}
& PPO
& Hand-Crafted Features
& Rumor suppression + control cost
& Optimal control theory, No control, $u_1$, $u_2$, $u_3$,
$u_1+u_2$, $u_1+u_3$, $u_2+u_3$ \\

\midrule
\multicolumn{5}{c}{\textbf{Opinion Shaping}}\\
\midrule

\cite{zhang2025beyond}
& PPO
& Network-level structural features
& Opinion alignment gain
& STORM, C-STORM \\

\cite{he2021reinforcement}
& Q-Learning
& N/A
& Effective opinion
& PageRank, SubGreedy, ICOM, MixStrategy \\

\cite{he2022}
& Q-Learning
& N/A
& Total positive opinion
& PageRank, Aral, ICOM \\

\bottomrule

\end{tabular}
\end{table*}

\subsection{Opinion Modeling}
Opinion shaping aims to influence the evolution of users' opinions toward a desired outcome, while opinion maximization specifically seeks to maximize the overall opinion in the network. Unlike influence maximization, which typically considers discrete activation states, these problems model opinions as continuous values that evolve through repeated social interactions~\cite{he2021reinforcement, he2022}. An external controller can intervene on selected users under a limited budget to guide this evolution. If $x_i^*$ denotes the equilibrium opinion of node $i$, a typical opinion-maximization objective is $ \max \sum_{i\in V} x_i^*$, subject to a budget constraint on the interventions.

COM~\cite{he2021reinforcement} addresses competitive opinion maximization in signed networks, where edges represent trust or distrust and each node has an opinion $x_i \in [-1,1]$. The objective is to select a seed set $S$ to maximize the total effective opinion after diffusion, defined as $F(S) = \sum_{v_i \in V_{a}^{+}} x_i + \sum_{v_j \in V_{a}^{-}} x_j$, where $V_{a}^{+}$ and $V_{a}^{-}$ denote activated nodes with positive and negative opinions, respectively. An activated dynamic opinion model integrates competitive IC diffusion with opinion dynamics, where activated nodes update their opinions using a stateless Q-learning rule: $Q(x_i^{t+1}) = Q(x_i^{t}) + \beta_t \left[ R(x_i^{t}) - Q(x_i^{t}) \right]$, and the reward captures signed neighbor influence based on opinion similarity. For seed selection, Q-learning uses the nodes activated by the player and its opponents as the state and adaptively selects among PageRank, SubGreedy, ICOM, and MixStrategy. To account for unknown opponent behavior, mixed-strategy Nash equilibrium is incorporated into the Q-learning-based seeding process. QDOM \cite{he2022} extends this by considering dynamic opinions with a single player. It combines an LT-based node activation model with dynamic opinion updates using stateless Q-learning. 

More recent work moves beyond scalar or binary opinion representations by explicitly modeling opinion uncertainty. DRIM~\cite{zhang2025beyond} is a dual-agent PPO-based framework for competitive IM, where a true-information party (TP) and a false-information party (FP) repeatedly select seeds to maximize the strength and reach of their competing opinions. Each user's opinion is represented as $\omega_i=(b_i,d_i,u_i,a_i)$, where $b_i+d_i+u_i=1$, with $b_i$, $d_i$, and $u_i$ denoting belief in true information, false information, and uncertainty, respectively, and $a_i$ representing prior belief. Rather than learning graph embeddings, DRIM represents the network state using handcrafted statistics of highly uncertain free users, capturing their connectivity and maximum degree. The PPO agents select among four seed-selection strategies: Active First (AF), Blocking First (BF), SubGreedy First (SGF), and Centrality First (CF). The immediate rewards measure the aggregate opinion strength of the respective parties. Although DRIM improves adaptability through deep RL and uncertainty-aware opinion modeling, similar to COM and QDOM, it restricts the action space to predefined seeding strategies rather than directly selecting seed nodes and relies on handcrafted network-state features instead of learned graph representations.

\subsection{Resource Allocation}
Resource allocation in networks focuses on efficiently distributing limited resources among interconnected nodes while satisfying system-level objectives and constraints. Unlike traditional allocation problems where entities are treated independently, network-based resource allocation must account for the fact that the utility of assigning a resource to one node may depend on its connections, neighboring nodes, and the evolving state of the network.

\subsubsection{Multi-Agent Methods}
Resource allocation in V2V (Vehicle-to-Vehicle) communication networks requires jointly managing transmission channels and power while maintaining communication performance. To address this problem, an RL-based approach~\cite{8633948} models each V2V link as an autonomous DQN agent that selects its transmission channel and power level based on local observations. It is formulated as an MDP, where the state includes channel conditions, interference levels, neighboring agents’ actions, remaining transmission load, and latency constraints. The action is selecting a transmission channel and power level, while the reward function is designed to jointly optimize multiple objectives, including maximizing V2I (Vehicle-to-Infrastructure) and V2V communication capacity and minimizing latency violations. Coordination among agents is facilitated by incorporating neighboring agents' previous channel selections into their local observations. 

Similar resource-allocation challenges arise in UAV communication networks, where multiple UAVs serve ground users over shared wireless channels and interfere with one another. An MARL-based approach~\cite{8807386} formulates it as a stochastic game, where each UAV acts as an independent Q-learning agent. Each UAV observes whether its measured Signal-to-Interference-plus-Noise Ratio (SINR) satisfies a predefined Quality-of-Service (QoS) threshold and selects an action consisting of a user, a subchannel, and a transmission power level. The reward balances the achieved throughput against power consumption, with a zero reward when the required QoS threshold is not satisfied.

Extending the approaches to improve resource-allocation decisions when agents have access to only limited local information, a GNN-assisted DRL framework~\cite{10697115} integrates graph-based information into V2X communications. V2V communication links are modeled as both graph nodes and DDQN agents, while their interference relationships are represented as weighted edges. An edge-weighted GraphSAGE model aggregates neighboring information to generate network-aware representations. These representations are combined with local observations, neighboring agents' previous channel selections, remaining transmission data, and transmission time to form the state. Each DDQN agent jointly selects a subchannel and transmission power level, while the reward promotes reliable, low-latency V2V communication and high V2I transmission rates. Although GraphSAGE provides richer network information, graph construction and neighborhood feature aggregation introduce additional computational overhead, which can become important in highly dynamic, latency-sensitive vehicular networks.

A broader resource-allocation setting is considered in Multi-access Edge Computing (MEC) enabled IoT networks, where communication, computing, and caching resources need to be jointly managed. An MARL approach~\cite{10044184} addresses this by enabling multiple MEC servers to cooperatively manage computation offloading and resource allocation to minimize system latency under limited resources. The optimization objective is formulated as:

\begin{equation}
\min J = \mathbb{E}
\left[
\lim_{|T|\rightarrow \infty}
\frac{1}{|T|}
\sum_{t\in T}
\frac{1}{N}
\sum_{l=1}^{N}
\sum_{k=1}^{K}
T_l q_{l,k}
\right],
\end{equation}
where $T_l$ denotes the task execution latency and $q_{l,k}$ is the probability that user $l$ requests task $k$. It is formulated as a POMDP, where each MEC server acts as a DQN agent with partial observations of the dynamic network environment. Each agent selects its transmission power and computation-offloading decision, while the immediate reward is defined as $r_t=-J$ to encourage latency minimization. Local observations are first encoded using an MLP, after which graph convolutional layers aggregate information from neighboring MEC servers. A multi-head attention mechanism further captures the relationships among neighboring agents.

Extending graph-based resource allocation to heterogeneous 6G networks, a GNN-based MARL framework~\cite{agila2024resource} addresses spectrum sharing among different types of communication links. The communication network is represented as a weighted graph, where communication pairs form the nodes and interference links are represented as edges. It is formulated as a cooperative multi-agent MDP, where each communication link acts as a DQN agent. The state of agent $l$ is defined as $s_l=(X_l,\mu_l)$, combining its local observation $X_l$ with the representation $\mu_l$ learned by the GNN, while its action selects a spectrum resource. All agents receive a common global reward based on the overall network throughput, encouraging cooperative spectrum allocation. 

These multi-agent approaches often rely on partial/local observations and simplified communication models, which may limit decision quality in highly dynamic environments. GNN-assisted methods improve coordination by incorporating neighborhood information, but introduce additional graph-construction and message-passing overhead, while DQN-based methods can face large state--action spaces and training instability as the network scales. Moreover, most approaches are evaluated in simulated network environments, leaving their robustness under real-world mobility, interference, and traffic dynamics less explored.

\renewcommand{\arraystretch}{1}
\setlength{\tabcolsep}{2.5pt}

\begin{table*}[!t]
\centering
\caption{Comparison of RL approaches for resource allocation, highlighting the RL method used, network representations, reward formulations, and evaluation baselines.}
\label{tab:resource}

\begin{tabular}{
>{\raggedright\arraybackslash}p{0.8cm}
>{\raggedright\arraybackslash}p{1.8cm}
>{\raggedright\arraybackslash}p{2.2cm}
>{\raggedright\arraybackslash}p{2.5cm}
>{\raggedright\arraybackslash}p{7.7cm}
}

\toprule
\textbf{Paper} &
\textbf{RL Method} &
\textbf{Network Representation} &
\textbf{Reward} &
\textbf{Baselines} \\
\midrule

\cite{8633948}
& Multi-agent DQN
& N/A
& Communication capacity + latency violations
& Random, Greedy/Heuristic, Interference-Aware \\

\cite{8807386}
& Independent Q-Learning
& N/A
& Communication performance + energy efficiency
& Matching-based, Random, Greedy \\

\cite{10697115}
& DDQN
& GraphSAGE
& V2I/V2V utility
& Random, Iterative Channel, Conventional DQN-based \\

\cite{zhao2020graph}
& Policy Gradient
& GCN
& Total SU Data Rate
& Lagrangian, Ant Colony, Particle Swarm Optimization (PSO), MARL \\

\cite{10044184}
& Multi-agent DQN
& GCN
& Latency
& All-Local Computing, All-Edge Offloading, Random Offloading,
DQN-Based Offloading \\

\cite{8993737}
& DQN
& GCN
& Fairness-aware throughput
& Random, Distributed Potential-Game Based, DRL without GCN \\

\cite{agila2024resource}
& Multi-Agent DQN
& GNN
& Global Throughput
& Random, SARL (Single-Agent), MARL without GNN, Greedy \\

\bottomrule

\end{tabular}
\end{table*}

\subsubsection{Single-Agent methods}

Resource allocation has also been studied in dynamic cognitive radio networks, where changing user locations continuously alter the interference structure. A GCN-based DRL framework~\cite{zhao2020graph} using policy gradients models the cognitive radio network (CRN) as a dynamic graph, where signal links are represented as nodes and interference relationships as edges. User mobility is simulated using a random-walk, resulting in an evolving graph topology. To avoid the requirement of accurate channel state information, channel conditions are estimated using distance-based path loss models derived from the graph. The observation captures user-distance distributions and resource occupancy, while the action jointly determines channel and power allocation, and the reward maximizes secondary-user performance while limiting interference to primary users.

Channel allocation in densely deployed Wireless Local Area Networks (WLANs) presents another resource-allocation challenge, where limited channels must be efficiently assigned among interfering Access Points (APs). A GCN-based DQN approach~\cite{8993737} addresses this problem by modeling the WLAN as a graph, where APs are represented as nodes and edges capture carrier-sensing relationships between APs.  It is formulated as an MDP, where the state consists of the graph topology and channel assignments, and the action is to select an AP and assign it a new channel. Unlike conventional throughput maximization approaches, the reward is defined as the average throughput of the lowest-performing 40$\%$. DDQN is enhanced with a dueling network and prioritized experience replay. The authors also introduce selective replay buffering, which stores transitions only after they are observed $\alpha$ times, and a transition can only be repeated $\beta$ times, thereby reducing overfitting.

\subsection{Link Prediction}

Link prediction aims to infer missing, future, or previously unobserved links between nodes in a graph based on its available network structure and node information. Formally, given a graph, the objective is to estimate the likelihood of an edge existing between disconnected nodes. Traditional approaches rely on heuristic similarity measures~\cite{Arrar2024}, such as Common Neighbors (CN), Jaccard Coefficient, Adamic-Adar (AA) Index, Preferential Attachment (PA), Katz Index, and Rooted PageRank, or on network embedding techniques that learn low-dimensional node representations for edge prediction. More recently, GNNs have significantly improved prediction accuracy by learning expressive structural representations directly from graph topology.

\subsubsection{Link prediction with varying aggregation scope}
Traditional GNN-based link prediction methods employ a fixed number of message-passing layers for all nodes, implicitly assuming that every node pair requires the same aggregation scope. However, different regions of a network often exhibit different structural characteristics, making a fixed aggregation depth suboptimal. LOP~\cite{10829721} (Local Optimization Policy) addresses this limitation by adaptively learning the aggregation scope for each node pair through a DQN. The state captures the features and local graph context of the node pair under consideration, while the action selects an aggregation hop count, which is applied to both endpoints. A GCN then aggregates information within the selected neighborhood scope to generate node representations for link prediction.
 
To improve information propagation, the framework introduces a virtual node connected to all graph nodes. It also incorporates classical topological heuristics, such as common neighbors and the Adamic-Adar index, as edge features to complement learned node representations. After training the GCN with the selected aggregation scope, the agent receives a reward based on improvements in validation link prediction performance relative to recent decisions. However, repeatedly constructing and training GNNs for different aggregation scopes and processing the virtual node introduce computational overhead, potentially limiting scalability to large networks.

\subsubsection{Link prediction in knowledge graphs}

Unlike conventional link prediction methods that learn static entity embeddings, TAgent~\cite{9413413} models temporal link prediction in dynamic knowledge graphs (KG) by learning reasoning paths from historical interactions. Given a query $(s,r,?,t)$, the agent starts from source entity $s$ and traverses facts occurring before the query time $t$ to identify the missing target entity. The problem is formulated as a POMDP and solved using REINFORCE, where the underlying state includes the source entity, current entity, query relation, target entity, and query timestamp. However, the target entity remains hidden from the agent's observation. Actions correspond to selecting outgoing temporal edges, and a terminal reward of $+1$ or $-1$ is assigned depending on whether the agent reaches the correct entity. 

TAgent captures temporal evolutionary patterns using the time difference $\Delta t$ between a historical fact and the query time, rather than relying on absolute timestamps, where  $\Delta t$ is used to filter relation embeddings through a gating mechanism that enables the model to learn temporal evolutionary patterns by assigning different importance to historical events depending on their timestamp. To capture multi-step reasoning paths, TAgent maintains a history representation using a GRU that summarizes previously traversed relations and guides future action selection. At each step, the policy network evaluates candidate actions using both the query relation and the accumulated path representation, and selects the next edge to traverse. 

While path-search methods such as MINERVA~\cite{das2018go} directly identify the answer through graph traversal, their predictions are restricted to entities reachable through the explored paths. To overcome this limitation, ReInform~\cite{speranskaya2022reinform} combines RL-based path selection with Transformer-based contextualized link prediction. Instead of using RL to directly predict the missing entity, it is employed to discover graph paths that provide the most informative context for a downstream predictor. The selected paths are then processed by a Transformer model to infer the missing entity from the entire entity space rather than restricting predictions to entities encountered during traversal. 

The predictor builds upon the CoKE architecture, using self-attention to capture relational dependencies within the supplied context. Two variants are considered: Transform-CoKE, which uses relation sequences without intermediate entities, and Transform-InterEnt, which additionally incorporates intermediate entities along the path.  A MINERVA-based RL agent selects the context paths, while the pretrained Transformer provides the reward. Specifically, after generating a path $c_N$, the agent receives a terminal reward equal to the probability assigned by the predictor to the correct entity. 

Unlike traditional embedding-based approaches such as TransE~\cite{bordes2013translating} and TransR~\cite{Lin_Liu_Sun_Liu_Zhu_2015}, which primarily model direct relationships between entities, an RL-based approach~\cite{8695558} focuses on explicitly discovering reasoning paths that connect source and target entities through multiple hops. The authors model KG traversal as a sequential decision-making problem within a probabilistic graphical model (PGM). Entities correspond to states and outgoing relations correspond to actions. To capture semantic information, entities and relations are represented using TransE embeddings. The framework introduces a binary optimality variable $O_\tau$ to indicate whether an action is optimal. By incorporating rewards into the probabilistic model, it assigns greater importance to reasoning paths with higher cumulative rewards, guiding the agent toward more useful paths for link prediction. A fully connected neural network parameterizes the stochastic policy, which is optimized using maximum-entropy policy gradients to encourage both rewarding paths and policy exploration.

Existing KG completion methods can be broadly categorized into embedding-based approaches and path-based reasoning methods. While embedding models such as TransE effectively capture local relational semantics, they often fail to exploit multi-hop reasoning paths between entities. Conversely, RL-based path search methods such as DeepPath~\cite{xiong-etal-2017-deeppath} and MARLPaR~\cite{8637433} leverage relational paths for reasoning but rely on manually designed reward functions that inadequately distinguish informative paths from less useful ones. To address these limitations, RLPath ~\cite{chen2022rlpath} jointly integrates RL- based path-search with KG representation learning to identify high-quality relation paths for link prediction. 

Its path-search component employs two agents: a relation agent that selects the next relation and an entity agent that selects the corresponding neighboring entity. The representation learning component extends TransE by incorporating discovered multi-hop relation paths into entity and relation embeddings. An attention mechanism evaluates the contributions of different paths to link prediction, sharing its parameters with the RL reward mechanism. This enables agents to prioritize paths according to their learned predictive importance.

\renewcommand{\arraystretch}{1}
\setlength{\tabcolsep}{2.5pt}

\begin{table*}[!t]
\centering
\caption{Comparison of RL approaches for link prediction, highlighting the RL method used, network representations, reward formulations, and evaluation baselines.}
\label{tab:link}

\begin{tabular}{
>{\raggedright\arraybackslash}p{0.8cm}
>{\raggedright\arraybackslash}p{1.9cm}
>{\raggedright\arraybackslash}p{2.2cm}
>{\raggedright\arraybackslash}p{2.5cm}
>{\raggedright\arraybackslash}p{7.6cm}
}

\toprule
\textbf{Paper} &
\textbf{RL Method} &
\textbf{Network Representation} &
\textbf{Reward} &
\textbf{Baselines} \\
\midrule

\cite{10829721}
& DQN
& GCN
& AUC gain
& AA, Jaccard, PA, RA, DeepWalk, Node2Vec, GNN, GCN, GAT,
GraphSAGE, A-DGN, GNAE, VGNAE, WalkPooling \\

\cite{9413413}
& REINFORCE
& GRUs
& $\pm 1$
& TransE, DistMult, SimplE, MINERVA, TA-TransE,
TA-DistMult, RE-NET \\

\cite{speranskaya2022reinform}
& MINERVA
& CoKE
& Prediction confidence
& MINERVA,
Transform-CoKE + (Random Sampling, MINERVA Paths),
Transform-InterEnt + (Random Sampling, MINERVA Paths) \\

\cite{8695558}
& Policy Gradients
& TransE
& Optimality reward
& PRA (Path Ranking Algorithm), TransE, TransR,
MINERVA, DeepPath \\

\cite{chen2022rlpath}
& Policy Gradient
& TransE
& Global accuracy + Path weight
& TransE, PTransE, DeepPath, MARLPaR, MINERVA,
M-Walk, DistMult, ComplEx, ConvE \\

\cite{10530435}
& DQN
& GRUs
& Prediction quality
& EvolveGCN, E-LSTM-D, TGAT, TNformer,
GloDyNE, TIP-GNN \\

\cite{das2018go}
& REINFORCE
& Learned with RL jointly
& Terminal Binary
& DistMult, ComplEx, ConvE, NTP, NTP-$\lambda$,
NeuralLP, Path-Baseline, DeepPath \\

\cite{jiang2024unraveling}
& Maximum-Entropy IRL
& NNSE
& Learned trajectory
& E-LSTM-D, EvolveGCN, TGAT, DNformer, GloDyNE \\

\bottomrule

\end{tabular}
\end{table*}

\subsubsection{Temporal link prediction}

Temporal link prediction in dynamic networks aims to forecast future interactions by learning network evolution from historical graph snapshots. Existing GNN and recurrent architectures often employ fixed network structures, limiting their adaptability to changing evolutionary patterns. Furthermore, recursive neighborhood aggregation makes these models vulnerable to adversarial perturbations, propagating noisy structural information across time. To address these challenges, SAGE-RL~\cite{10530435} employs a DQN-based Self-Adaptive Policy Network (SPN) to dynamically select a suitable temporal encoder for each graph snapshot sequence. The framework consists of two components: a State Encoding Network (SEN), which learns structural and temporal information from historical graph snapshots, and an SPN, which selects a suitable SEN architecture. The SEN uses stable gates to reduce the effect of noisy or perturbed graph information and incorporates higher-order topological features to capture network structure. The learned representations are then passed through an MLP to predict the next graph snapshot.

Instead of using the same encoder architecture for every snapshot sequence, SAGE-RL constructs nine SEN variants by combining different GCN depths with stable input, forget, and output gates. The SPN employs a Deep Q-Network (DQN) to dynamically select the most suitable SEN architecture for each snapshot sequence. Given a state corresponding to a temporal graph sequence, the agent chooses an encoder architecture as an action and receives a reward based on the accuracy of the predicted adjacency matrix.  

\subsubsection{Imitation Learning Methods}

DN-IRL~\cite{jiang2024unraveling} interprets observed human interactions as expert demonstrations rather than directly learning a supervised mapping from historical to future links. It is formulated as an MDP, where the state consists of the $n$ most recent links, and the action selects the next link to form. The current network structure is represented using Node Neighborhood Structure Embedding (NNSE), where each node $v_i$ is represented using the number of walks originating from it at different hop lengths, and the resulting structural vectors are transformed into learnable node embeddings. Instead of assuming a predefined reward, it employs maximum-entropy inverse RL to infer the latent reward. The reward parameters are optimized by maximizing the likelihood of the observed expert trajectories, effectively encouraging the expected state features generated by the agent to match those of real social behavior. This reward is subsequently used to optimize a stochastic link-prediction policy through Monte Carlo policy gradient.

\subsection{Community Detection}
Community detection is a fundamental network analysis task that aims to identify groups of nodes that are densely connected internally and sparsely connected to other groups. It helps uncover the underlying structure of complex networks, with applications in social group identification, recommendation systems, and biological network analysis. Traditional approaches typically rely on predefined structural measures or optimization objectives, which may limit their adaptability to diverse network structures. RL has emerged as a promising alternative by formulating community detection as a sequential decision-making problem, where an agent learns to identify or refine communities through interactions with the network. Existing RL-based approaches employ different strategies, including node-level community assignments~\cite{9308197}, community expansion~\cite{kdcq-qfww}, evolutionary search guidance~\cite{10831561, 11206366}, and adaptive selection of community counts~\cite{a19060484}. These approaches enable agents to learn community formation strategies using feedback based on structural quality measures, such as modularity, intracommunity cohesion, and intercommunity separation.

\renewcommand{\arraystretch}{1}
\setlength{\tabcolsep}{2.5pt}

\begin{table}[!t]
\centering
\caption{Comparison of RL approaches for community detection, highlighting the RL method used, network representations, reward formulations, and evaluation baselines.}
\label{tab:community}

\begin{tabular}{
>{\raggedright\arraybackslash}p{0.8cm}
>{\raggedright\arraybackslash}p{2.7cm}
>{\raggedright\arraybackslash}p{2.5cm}
>{\raggedright\arraybackslash}p{2.5cm}
>{\raggedright\arraybackslash}p{6.5cm}
}

\toprule
\textbf{Paper} &
\textbf{RL Method} &
\textbf{Network representation} &
\textbf{Reward} &
\textbf{Baselines} \\
\midrule

\cite{9308197} & Multi-Agent Q-Learning & Local neighborhood & Modularity & FN, LPA, GALS, DLACD\\

\cite{11383635} & Multi-Agent Q-Learning & Local neighborhood & Local cohesion & QLCD, LCDPC1, Clauset, LWP, LCD\\

\cite{kdcq-qfww} & Multi-Agent DQN & DeepWalk + community centroids & Community compactness and separateness & Louvain, Leiden, EL-Trans, LCDS-A, LCDPC, LCDMD, LCDCN\\

\cite{11582825} & REINFORCE & GCN & Weighted modularity & Affinity Propagation, Normalized Cuts, Louvain, VGAE-CD, Static GNN\\

\cite{10831561} & Q-Learning + Evolutionary & Locus-based adjacency & Modularity & MOGA-Net, MOEA/D-Net, QLCD, TNS-LPA, GEMFT\\

\cite{11206366} & Q-Learning + Evolutionary & Locus-based adjacency & Modularity & GN, NE-PSO, GA-net, Meme-net, MOCD, MOEAD-net, MOGA-net, CDGE, OLCRE, AntLP\\

\cite{ni2025slrl} & Policy Gradient & Incremental Graph Pointer Network & F-score & M, SLSS, CommunityAF, SEAL, CLARE\\

\cite{a19060484} & DDQN & Spectral propagation + MLP + dual-view contrastive & Community compactness and separateness & MGAE, DAEGC, ARGA, AGE, MVGRL, DFCN, GDCL, GCA, DCRN, ProGCL, SUBLIME, RGC, DDQN + Hard, DDQN + Polyak\\

\bottomrule

\end{tabular}
\end{table}

QLCD~\cite{9308197} is a decentralized multi-agent Q-learning framework that models community detection as a cooperative game. Each node acts as an agent that selects itself or a neighbor to form community associations, while a shared modularity-based reward guides the agents toward a global network partition without requiring knowledge of other agents' actions. However, assigning the same reward to every agent makes it difficult to distinguish individual contributions. DRL-CD ~\cite{11383635} extends QLCD by replacing its global modularity reward with a locally computed cohesion reward. Each node acts as an independent Q-learning agent that decides whether to remain in its current community or join a neighboring community. However, local cohesion may not ensure globally well-separated communities, and agents changing communities independently can make learning unstable. Rather than assigning an agent to each node, MDQN~\cite{kdcq-qfww} adopts a community-level multiagent framework in which each community is controlled by an independent DQN agent. DeepWalk embeddings identify important, well-separated seed nodes, after which agents expand their communities by selecting unassigned neighboring nodes using rewards based on intra-community compactness and inter-community separation. However, poor embeddings or seed choices can affect later assignments, while independently learning agents face instability as changes in one community affect the rewards of others.

Moving beyond sequential community expansion, MVRL-CD~\cite{11582825} learns to generate complete community partitions through policy-gradient. It combines two GCN encoders to capture interaction and organizational network views and adaptively fuses their embeddings. A policy-gradient agent assigns community labels to all nodes simultaneously using a reward that combines modularity from both views, supported by supervised and entropy-based losses. However, the method requires ground-truth labels and uses global fusion weights that may overlook node-specific differences between views. Instead of directly constructing communities, MOCD-RL~\cite{10831561} combines Q-learning with evolutionary optimization (EO) to generate and improve multiple candidate community partitions. It aims to strengthen connections within communities while reducing connections between them. Q-learning identifies promising node movements in the mutation step of evolutionary optimization, using an $\epsilon-$ gradient greedy strategy that combines random exploration, learned decisions, and local structural improvements. MaRLA-MoEA~\cite{11206366} extends this approach to a multi-agent setting, where each node acts as a Q-learning agent to guide evolutionary search.   Although both methods improve community detection accuracy, combining RL and EO introduces computational overhead and limits scalability to large networks.

Unlike methods that learn a general community structure from training examples, SLRL~\cite{ni2025slrl} adapts community detection to the local network of each query node through a three-stage framework. An RL-based extractor first identifies a rough local community, after which graph-kernel similarity and spectral clustering select structurally relevant training communities. An RL-based expander is fine-tuned on these communities to generate the final community. Both agents use an incremental Graph Pointer Network and policy-gradient learning with F-score as a reward. However, its dependence on known communities and initial extraction quality may limit generalization, while query-specific fine-tuning introduces computational overhead for many query nodes. Another challenge arises when the number of communities is unknown. GCR-NET~\cite{a19060484} addresses this by determining the number of communities in attributed networks using RL. It combines topology-aware feature propagation and contrastive learning to generate node embeddings, while an RL agent selects the community count using rewards based on within-community compactness and between-community separation. Double DQN-inspired value estimation and gradual network updates improve training stability. However, the method requires a predefined range of community counts, and its contrastive learning component limits scalability to large networks.

\subsection{Robustness}

FINDER~\cite{Fan2020} addresses the generic
key-player identification problem in complex networks, where the objective is to determine an ordered set of nodes whose removal or activation maximally changes a predefined network functionality. Using network connectivity as the functionality measure, it seeks a node-removal sequence $(v_1,\ldots,v_N)$ that minimizes the Accumulated Normalized Connectivity (ANC),
\begin{equation}
R(v_1,\ldots,v_N)
=
\frac{1}{N}
\sum_{k=1}^{N}
\frac{
\sigma\!\left(G\setminus\{v_1,\ldots,v_k\}\right)
}{
\sigma(G)
},
\end{equation}
where $\sigma(\cdot)$ can represent a connectivity measure. This is formulated as an MDP and solved using n-step Q-learning, in which the state is the current residual graph, an action removes or activates a candidate node, the reward corresponds to the resulting decrease in normalized connectivity, and a GraphSAGE-like encoder is used to generate the embeddings. In addition to node embeddings, a virtual node connected to all real nodes is introduced to obtain a global graph representation, enabling the model to jointly encode local candidate structure and the state of the entire residual network. The candidate-node and graph-level embeddings are combined through an outer-product interaction and passed to an MLP that estimates the long-term Q-value.

\section{Open Challenges and Future Directions}
\label{sec:challenges}

Although reinforcement learning has shown strong potential for solving network science problems, the field is still at an early stage. Existing studies demonstrate that RL can learn adaptive policies for the specified task. However, several methodological and practical challenges remain open. In this section, we discuss key limitations in the current literature and outline promising future research directions.

\begin{enumerate}

    \item \textbf{Limited Fairness Considerations:} Most existing RL-based methods for network science optimize task-specific utility, overlooking potential disparities across individuals and demographic or social groups. Although fairness-aware methods have been proposed for community detection~\cite{corriera2026individual,de2025measuring}, link prediction~\cite{saxena2022hm}, misinformation mitigation~\cite{saxena2023fairness}, opinion formation~\cite{stkepien2026fairness}, and node ranking~\cite{kumar2026fairness,tsioutsiouliklis2021fairness}, fairness-aware RL frameworks~\cite{gajane2022survey} remain limited in the literature. Existing studies have primarily explored group fairness in influence maximization~\cite{wang2025faim,saxena2026dq4fairim}, leaving other network science problems largely unexplored. Future research should incorporate individual and group fairness into RL reward functions, policy optimization, and decision-making constraints to balance fairness and task-specific utility across network science applications.
   
\item \textbf{Dependence on Simulation-Based Training:} Most existing RL-based methods for network science rely on interactions with simulated environments during training, which can be computationally expensive and may not accurately capture real-world network dynamics. Offline RL remains largely unexplored and offers a promising alternative by enabling agents to learn policies from historical network interaction data without further interaction with the environment. However, distribution shifts and extrapolation errors may lead to unreliable value estimates for actions rarely observed in the training data. Future research should explore conservative policy learning, behavior regularization, and uncertainty-aware value estimation to develop reliable offline RL methods for network science.

\item \textbf{Modeling Higher-Order Interactions:} Most existing RL-based methods assume pairwise interactions, whereas many real-world networks, such as group communication, scientific collaboration, and biological networks, exhibit higher-order interactions that cannot be adequately captured by simple graphs. Although hypergraphs provide a more expressive representation of such interactions, RL-based methods for hypergraphs remain largely unexplored. Future research should focus on integrating hypergraph representation learning with RL and designing action spaces and reward functions that explicitly account for higher-order interactions, group-level interventions, and collective diffusion dynamics.

\item \textbf{Adapting to Evolving Networks:} Many existing RL-based methods assume static network structures, whereas real-world networks evolve through changes in connectivity, node participation, and diffusion dynamics. This assumption limits their applicability to dynamic environments. Future research should focus on integrating dynamic NRL techniques~\cite{saxena2026revisiting} with RL to learn policies that adapt to the addition and removal of nodes and edges, as well as evolving propagation patterns. Temporal GNNs, recurrent graph encoders, and continuous-time dynamic graph models offer promising directions for capturing network evolution and enabling adaptive decision-making.

\item \textbf{Generalization Across Networks:} Although learning transferable policies is a key motivation for applying RL to network science, generalization across networks with different structural properties and diffusion dynamics remains challenging. Future research should explore meta-learning, domain adaptation, graph augmentation, transfer learning, and pretraining on diverse graph families to improve policy transferability. Furthermore, rather than evaluating learned policies on subgraphs of the same network, future studies should adopt rigorous cross-network evaluation protocols using diverse synthetic and real-world networks with varying sizes, densities, degree distributions, community structures, and homophily levels.

\item \textbf{Scalability to Large-Scale Networks:} Scalability remains a major challenge in RL-based network science due to large state and action spaces, expensive reward computations through Monte Carlo simulations, and the computational overhead of GNN-based message passing. These challenges become particularly significant for real-world networks with millions of nodes and edges. Future research should explore scalable RL frameworks leveraging subgraph sampling, hierarchical decision-making, and multi-agent decomposition. For example, hierarchical policies can first select a community and then a node within it, reducing the effective action space and improving computational and training efficiency.

\item \textbf{Robustness and Uncertainty:} Real-world networks are noisy and uncertain. Edges may be missing, node attributes may be incomplete, diffusion probabilities may be unknown, and adversaries may manipulate information flows. RL agents trained under clean assumptions may fail when deployed in noisy environments. Future work should develop robust RL methods that can handle uncertainty in graph structure, node attributes, and diffusion dynamics.

\item \textbf{Interpretability and Trustworthy Decision-Making:} Most deep RL-based methods lack interpretability, making it difficult to understand why certain nodes, communities, or interventions are selected. This is particularly concerning in high-impact applications such as public health, misinformation mitigation, and social interventions. Future research should develop interpretable RL methods by leveraging feature attribution, counterfactual explanations, attention-based mechanisms, and policy visualization. Furthermore, incorporating fairness, privacy, safety, and accountability into RL frameworks is essential for the trustworthy deployment of RL-based methods in real-world network applications. 

\item \textbf{Benchmarking and Reproducibility:} The lack of standardized benchmarks remains a major challenge in RL-based network science. Existing studies use different datasets, diffusion models, reward functions, baselines, training settings, and evaluation metrics, hindering systematic comparisons. Moreover, Saxena~\cite{saxena2026reproducibility} highlighted that only 25\% of studies provide source code, limiting reproducibility. Future research should establish standardized benchmark suites and evaluation protocols and promote open sharing of code and datasets to facilitate reliable performance comparisons, reproducibility, and assessment of generalizability across networks and tasks.

\end{enumerate}

A major emerging trend in RL for network science is the use of LLMs as graph reasoners, network agents, and language-based policies \cite{mallick2026llms}. Recent work uses reinforcement learning to align LLMs with graph-specific objectives through verifiable graph rewards~\cite{guo2025g1}, explicit reasoning traces~\cite{wu2025graph}, knowledge-graph feedback~\cite{yan2025rlkgf}, temporal link prediction rewards~\cite{ding2025self}, simulated engagement models~\cite{coppolillo2025engagement}, and influence-maximization objectives~\cite{jin2024synthetic}. This line of work expands RL for network science beyond traditional graph algorithms toward language-based systems that can reason about, generate, and intervene in networked environments.

\section{Conclusion}
\label{sec:conclusion}

Many network science problems can be formulated as sequential decision-making problems over graphs. While traditional methods have achieved significant success, their computational dependency or modeling assumptions can limit their use on large or evolving networks. RL addresses these limitations by formulating them as MDPs and learning decision-making policies by interacting with the graph. Additionally, the integration of RL with NRL techniques has enabled generalizable solutions capable of operating on large, complex networks. This survey presents a comprehensive review of RL methods for downstream tasks in network science, including influence maximization, rumor blocking, opinion shaping, link prediction, resource allocation, community detection, and robustness. It is observed that value-based methods, particularly DQN and its variants, are currently dominantly used in the literature due to the discrete-action nature of many network science tasks. Also, NRL methods play a crucial role in enabling RL agents to operate on graph-structured data, with the evolution from classical embedding methods to modern GNNs significantly improving representation quality and generalization capability. This survey further highlights several important research challenges and opportunities. 

Overall, RL is transforming how network science problems are approached, shifting the focus from solving individual instances to learning reusable, adaptive decision-making policies. Rather than replacing traditional optimization and graph-theoretic methods, RL should be viewed as a complementary paradigm that combines learning, adaptation, and generalization with the strong theoretical foundations of classical network science. Future progress will likely arise from hybrid approaches that integrate RL, graph representation learning, optimization theory, and domain-specific knowledge. Such developments have the potential to enable scalable, fair, robust, and trustworthy decision-making systems capable of addressing increasingly complex challenges in modern networked environments.

\bibliographystyle{ACM-Reference-Format}
\bibliography{ref}

@inproceedings{10.1145/956750.956769,
author = {Kempe, David and Kleinberg, Jon and Tardos, {\'E}va},
title = {Maximizing the spread of influence through a social network},
year = {2003},
isbn = {1581137370},
publisher = {Association for Computing Machinery},
address = {New York, NY, USA},
url = {https://doi.org/10.1145/956750.956769},
doi = {10.1145/956750.956769},
booktitle = {Proceedings of the Ninth ACM SIGKDD International Conference on Knowledge Discovery and Data Mining},
pages = {137–146},
numpages = {10},
location = {Washington, D.C.},
series = {KDD '03}
}

@article{KIM2015145,
title = {Social network targeting to maximise population behaviour change: a cluster randomised controlled trial},
journal = {The Lancet},
volume = {386},
number = {9989},
pages = {145-153},
year = {2015},
issn = {0140-6736},
doi = {https://doi.org/10.1016/S0140-6736(15)60095-2},
url = {https://www.sciencedirect.com/science/article/pii/S0140673615600952},
author = {David A Kim and Alison R Hwong and Derek Stafford and D Alex Hughes and A James O'Malley and James H Fowler and Nicholas A Christakis}
}

@article{RevModPhys.87.925,
  title = {Epidemic processes in complex networks},
  author = {Pastor-Satorras, Romualdo and Castellano, Claudio and Van Mieghem, Piet and Vespignani, Alessandro},
  journal = {Rev. Mod. Phys.},
  volume = {87},
  issue = {3},
  pages = {925--979},
  numpages = {55},
  year = {2015},
  month = {Aug},
  publisher = {American Physical Society},
  doi = {10.1103/RevModPhys.87.925},
  url = {https://link.aps.org/doi/10.1103/RevModPhys.87.925}
}

@inproceedings{budak2011limiting,
  title={Limiting the spread of misinformation in social networks},
  author={Budak, Ceren and Agrawal, Divyakant and El Abbadi, Amr},
  booktitle={Proceedings of the 20th international conference on World wide web},
  pages={665--674},
  year={2011}
}

@article{BARTHELEMY20111,
title = {Spatial networks},
journal = {Physics Reports},
volume = {499},
number = {1},
pages = {1-101},
year = {2011},
issn = {0370-1573},
doi = {https://doi.org/10.1016/j.physrep.2010.11.002},
url = {https://www.sciencedirect.com/science/article/pii/S037015731000308X},
author = {Marc Barthélemy}
}

@article{Lin_Liu_Sun_Liu_Zhu_2015, 
title={Learning Entity and Relation Embeddings for Knowledge Graph Completion}, 
volume={29}, 
url={https://ojs.aaai.org/index.php/AAAI/article/view/9491}, 
DOI={10.1609/aaai.v29i1.9491}, 
abstractNote={ &amp;lt;p&amp;gt; Knowledge graph completion aims to perform link prediction between entities. In this paper, we consider the approach of knowledge graph embeddings. Recently, models such as TransE and TransH build entity and relation embeddings by regarding a relation as translation from head entity to tail entity. We note that these models simply put both entities and relations within the same semantic space. In fact, an entity may have multiple aspects and various relations may focus on different aspects of entities, which makes a common space insufficient for modeling. In this paper, we propose TransR to build entity and relation embeddings in separate entity space and relation spaces. Afterwards, we learn embeddings by first projecting entities from entity space to corresponding relation space and then building translations between projected entities. In experiments, we evaluate our models on three tasks including link prediction, triple classification and relational fact extraction. Experimental results show significant and consistent improvements compared to state-of-the-art baselines including TransE and TransH. &amp;lt;/p&amp;gt; }, 
number={1}, 
journal={Proceedings of the AAAI Conference on Artificial Intelligence}, 
author={Lin, Yankai and Liu, Zhiyuan and Sun, Maosong and Liu, Yang and Zhu, Xuan}, 
year={2015}, 
month={Feb.} 
}

@ARTICLE{imsurvey,
  author={Li, Yuchen and Fan, Ju and Wang, Yanhao and Tan, Kian-Lee},
  journal={IEEE Transactions on Knowledge and Data Engineering}, 
  title={Influence Maximization on Social Graphs: A Survey}, 
  year={2018},
  volume={30},
  number={10},
  pages={1852-1872},
  doi={10.1109/TKDE.2018.2807843}
  }

@article{stoica,
author = {Stoica, Ana-Andreea and Chaintreau, Augustin},
year = {2019},
month = {05},
pages = {569-574},
title = {Fairness in Social Influence Maximization},
isbn = {978-1-4503-6675-5},
journal = {WWW '19: Companion Proceedings of The 2019 World Wide Web Conference},
doi = {10.1145/3308560.3317588}
}

@article{piano,
  title={PIANO: Influence maximization meets deep reinforcement learning},
  author={Li, Hui and Xu, Mengting and Bhowmick, Sourav S and Rayhan, Joty Shafiq and Sun, Changsheng and Cui, Jiangtao},
  journal={IEEE Transactions on Computational Social Systems},
  volume={10},
  number={3},
  pages={1288--1300},
  year={2022},
  publisher={IEEE}
}

@article{you2025influence,
  title={Influence maximization under imbalanced heterogeneous networks via lightweight reinforcement learning with prior knowledge},
  author={You, Kehong and Liu, Sanyang and Bai, Yiguang},
  journal={Complex \& Intelligent Systems},
  volume={11},
  number={1},
  pages={40},
  year={2025},
  publisher={Springer}
}

@article{ma2022influence,
  title={Influence maximization in complex networks by using evolutionary deep reinforcement learning},
  author={Ma, Lijia and Shao, Zengyang and Li, Xiaocong and Lin, Qiuzhen and Li, Jianqiang and Leung, Victor CM and Nandi, Asoke K},
  journal={IEEE Transactions on Emerging Topics in Computational Intelligence},
  volume={7},
  number={4},
  pages={995--1009},
  year={2022},
  publisher={IEEE}
}

@article{panchendrarajan2023topic,
  title={Topic-based influential user detection: a survey},
  author={Panchendrarajan, Rrubaa and Saxena, Akrati},
  journal={Applied Intelligence},
  volume={53},
  number={5},
  pages={5998--6024},
  year={2023},
  publisher={Springer}
}

@inproceedings{chen2021contingency,
  title={Contingency-aware influence maximization: A reinforcement learning approach},
  author={Chen, Haipeng and Qiu, Wei and Ou, Han-Ching and An, Bo and Tambe, Milind},
  booktitle={Uncertainty in Artificial Intelligence},
  pages={1535--1545},
  year={2021},
  organization={PMLR}
}

@article{tian2020deep,
  title={Deep reinforcement learning-based approach to tackle topic-aware influence maximization},
  author={Tian, Shan and Mo, Songsong and Wang, Liwei and Peng, Zhiyong},
  journal={Data Science and Engineering},
  volume={5},
  number={1},
  pages={1--11},
  year={2020},
  publisher={Springer}
}

@article{halal2025topic,
  title={Topic-aware influence maximization with deep reinforcement learning and graph attention networks},
  author={Halal, Taha and Cautis, Bogdan and Groz, Beno{\^\i}t and Gao, Ruize},
  journal={Data Mining and Knowledge Discovery},
  volume={39},
  number={6},
  pages={71},
  year={2025},
  publisher={Springer}
}

@article{chen2022touplegdd,
  title={ToupleGDD: A Fine-Designed Solution of Influence Maximization by Deep Reinforcement Learning},
  author={Chen, Tiantian and Yan, Siwen and Guo, Jianxiong and Wu, Weili},
  journal={arXiv preprint arXiv:2210.07500},
  year={2022}
  }

@ARTICLE{ghosh,
  author={Ghosh, Smita and Chen, Tiantian and Wu, Weili},
  journal={IEEE Transactions on Computational Social Systems}, 
  title={Enhanced Group Influence Maximization in Social Networks Using Deep Reinforcement Learning}, 
  year={2025},
  volume={12},
  number={2},
  pages={573-585}
  }

@article{song2025online,
  title={Online dynamic influence maximization based on deep reinforcement learning},
  author={Song, Nuan and Sheng, Wei and Sun, Yanhao and Lin, Tianwei and Wang, Zeyu and Xu, Zhanxue and Yang, Fei and Zhang, Yatao and Li, Dong},
  journal={Neurocomputing},
  volume={618},
  pages={129117},
  year={2025},
  publisher={Elsevier}
}

@article{yang2024balanced,
  title={Balanced influence maximization in social networks based on deep reinforcement learning},
  author={Yang, Shuxin and Du, Quanming and Zhu, Guixiang and Cao, Jie and Chen, Lei and Qin, Weiping and Wang, Youquan},
  journal={Neural Networks},
  volume={169},
  pages={334--351},
  year={2024},
  publisher={Elsevier}
}

@article{wang2025dgn,
  title={DGN: influence maximization based on deep reinforcement learning: J. Wang et al.},
  author={Wang, Jingwen and Cao, Zhoulin and Xie, Chunzhi and Li, Yanli and Liu, Jia and Gao, Zhisheng},
  journal={The Journal of Supercomputing},
  volume={81},
  number={1},
  pages={130},
  year={2025},
  publisher={Springer}
}

@article{sun2025deep,
  title={Deep reinforcement learning-based influence maximization for heterogeneous hypergraphs},
  author={Sun, Yanhao and Wu, Jie and Song, Nuan and Lin, Tianwei and Li, Longxiang and Li, Dong},
  journal={Physica A: Statistical Mechanics and its Applications},
  volume={660},
  pages={130361},
  year={2025},
  publisher={Elsevier}
}

@inproceedings{wang2025faim,
  title={FAIM-RL: A Reinforcement Learning Approach for Fairness-Aware Adaptive Influence Maximization},
  author={Wang, Fangzheng and Zhou, Yi and Wang, Yanhao and Karras, Panagiotis and Li, Yuchen},
  booktitle={2025 IEEE International Conference on Data Mining (ICDM)},
  pages={783--792},
  year={2025},
  organization={IEEE}
}

@article{ou2025residual,
  title={A residual graph reinforcement learning for budgeted influence maximization},
  author={Ou, Lizhen and Tang, Xueyan and Cai, Wentong and Tang, Wenjie},
  journal={Knowledge-Based Systems},
  volume={320},
  pages={113553},
  year={2025},
  publisher={Elsevier}
}

@inproceedings{goindani2020social,
  title={Social reinforcement learning to combat fake news spread},
  author={Goindani, Mahak and Neville, Jennifer},
  booktitle={Uncertainty in Artificial Intelligence},
  pages={1006--1016},
  year={2020},
  organization={PMLR}
}

@article{he2022reinforcement,
  title={Reinforcement learning-based rumor blocking approach in directed social networks},
  author={He, Qiang and Lv, Yingjie and Wang, Xingwei and Huang, Min and Cai, Yuliang},
  journal={IEEE Systems Journal},
  volume={16},
  number={4},
  pages={6457--6467},
  year={2022},
  publisher={IEEE}
}

@article{jiang2023deep,
  title={Deep reinforcement learning-based approach for rumor influence minimization in social networks},
  author={Jiang, Jiajian and Chen, Xiaoliang and Huang, Zexia and Li, Xianyong and Du, Yajun},
  journal={Applied Intelligence},
  volume={53},
  number={17},
  pages={20293--20310},
  year={2023},
  publisher={Springer}
}

@article{hasan2025multiple,
  title={Multiple Q-DQN Algorithm based Rumor Control in Social Networks},
  author={Hasan, Zainab and Nawaf, Huda Naji},
  journal={Journal of Intelligent Informatics, Networking, and Cybersecurity},
  volume={2},
  number={1},
  pages={1},
  year={2025}
}

@article{he2026uncertainty,
  title={Uncertainty Rumor Blocking in Social Networks: A Graph Inverse Reinforcement Learning Approach},
  author={He, Qiang and Tang, Zhen and Jiang, Runze and Zhang, Zelin and Fang, Hui and Wang, Xingwei and Ma, Lianbo and Yu, Keping},
  journal={IEEE Transactions on Networking},
  year={2026},
  publisher={IEEE}
}

@article{tang2025stop,
  title={Stop Rumors Fast: A Multi-Objective Blocking Approach with Deep Reinforcement Learning in Social Networks},
  author={Tang, Zhen and He, Qiang and Jiang, Runze and Zhang, Zelin and Fang, Hui and Wang, Xingwei and Ma, Lianbo},
  journal={IEEE Transactions on Artificial Intelligence},
  year={2025},
  publisher={IEEE}
}

@article{zhong2025rumor,
  title={Rumor suppression in a three-layer network: A reinforcement learning algorithm},
  author={Zhong, Xiaojing and Zhang, Jing and Wang, Aojing and Liu, Guiyun and Deng, Feiqi and Wang, Jianhui},
  journal={IEEE Transactions on Network Science and Engineering},
  year={2025},
  publisher={IEEE}
}

@article{kundu2024rumor,
  title={Rumor containment in hypergraph representation of social networks: A deep reinforcement learning-based solution},
  author={Kundu, Gouri and Ghosh, Smita and Choudhury, Sankhayan},
  journal={IEEE Transactions on Computational Social Systems},
  volume={12},
  number={4},
  pages={1653--1664},
  year={2024},
  publisher={IEEE}
}

@article{he2021reinforcement,
  title={Reinforcement-learning-based competitive opinion maximization approach in signed social networks},
  author={He, Qiang and Wang, Xingwei and Zhao, Yong and Yi, Bo and Lu, Xijia and Yang, Mingzhou and Huang, Min},
  journal={IEEE Transactions on Computational Social Systems},
  volume={9},
  number={5},
  pages={1505--1514},
  year={2021},
  publisher={IEEE}
}

@article{he2022,
  title={Reinforcement-learning-based dynamic opinion maximization framework in signed social networks},
  author={He, Qiang and Lv, Yingjie and Wang, Xingwei and Li, Jianhua and Huang, Min and Ma, Lianbo and Cai, Yuliang},
  journal={IEEE Transactions on Cognitive and Developmental Systems},
  volume={15},
  number={1},
  pages={54--64},
  year={2022},
  publisher={IEEE}
}

@article{wu2023gac,
  title={GAC: A deep reinforcement learning model toward user incentivization in unknown social networks},
  author={Wu, Shiqing and Li, Weihua and Bai, Quan},
  journal={Knowledge-Based Systems},
  volume={259},
  pages={110060},
  year={2023},
  publisher={Elsevier}
}

@incollection{arya2022node,
  title={Node classification using deep learning in social networks},
  author={Arya, Aikta and Pandey, Pradumn Kumar and Saxena, Akrati},
  booktitle={Deep learning for social media data analytics},
  pages={3--26},
  year={2022},
  publisher={Springer}
}

@article{de2025measuring,
  title={Measuring group fairness in community detection},
  author={De Vink, Elze and Takes, Frank W and Saxena, Akrati},
  journal={Plos one},
  volume={20},
  number={11},
  pages={e0336212},
  year={2025},
  publisher={Public Library of Science, San Francisco, CA USA}
}

@article{corriera2026individual,
  title={Individual fairness in community detection: quantitative measure and comparative evaluation},
  author={Corriera, Fabrizio and Takes, Frank W and Saxena, Akrati},
  journal={Social Network Analysis and Mining},
  year={2026},
  publisher={Springer}
}

@inproceedings{tsioutsiouliklis2021fairness,
  title={Fairness-aware pagerank},
  author={Tsioutsiouliklis, Sotiris and Pitoura, Evaggelia and Tsaparas, Panayiotis and Kleftakis, Ilias and Mamoulis, Nikos},
  booktitle={Proceedings of the Web Conference 2021},
  pages={3815--3826},
  year={2021}
}

@article{kumar2026fairness,
  title={Fairness-sensitive pagerank approximation},
  author={Kumar, Mukesh and Dixit, Gaurav and Saxena, Akrati},
  journal={ACM Transactions on Knowledge Discovery from Data},
  year={2026},
  publisher={ACM, New York, NY}
}

@inproceedings{saxena2020mitigating,
  title={Mitigating misinformation in online social network with top-k debunkers and evolving user opinions},
  author={Saxena, Akrati and Hsu, Wynne and Lee, Mong Li and Leong Chieu, Hai and Ng, Lynette and Teow, Loo Nin},
  booktitle={Companion proceedings of the web conference 2020},
  pages={363--370},
  year={2020}
}

@incollection{peralta2025opinion,
  title={Opinion dynamics in social networks: From models to data},
  author={Peralta, Antonio F and Kert{\'e}sz, J{\'a}nos and I{\~n}iguez, Gerardo},
  booktitle={Handbook of Computational Social Science},
  pages={384--406},
  year={2025},
  publisher={Edward Elgar Publishing Limited}
}

@article{saxena2023fairness,
  title={Fairness-aware fake news mitigation using counter information propagation: A. Saxena et al.},
  author={Saxena, Akrati and Guti{\'e}rrez Bierbooms, Cristina and Pechenizkiy, Mykola},
  journal={Applied Intelligence},
  volume={53},
  number={22},
  pages={27483--27504},
  year={2023},
  publisher={Springer}
}

@inproceedings{saxena2026reproducibility,
  title={Reproducibility Challenges in Computational Network Science: Evidence, Causes, and Recommendations},
  author={Saxena, Akrati},
  booktitle={Proceedings of the 4th ACM Conference on Reproducibility and Replicability},
  pages={138--157},
  year={2026}
}

@article{saxena2022hm,
  title={HM-EIICT: Fairness-aware link prediction in complex networks using community information},
  author={Saxena, Akrati and Fletcher, George and Pechenizkiy, Mykola},
  journal={Journal of Combinatorial Optimization},
  volume={44},
  number={4},
  pages={2853--2870},
  year={2022},
  publisher={Springer}
}

@article{stkepien2026fairness,
  title={Fairness in Opinion Dynamics},
  author={St{\k{e}}pie{\'n}, Stanis{\l}aw and Janik, Michalina and Nurek, Mateusz and Saxena, Akrati and Michalski, Rados{\l}aw},
  journal={arXiv preprint arXiv:2601.03859},
  year={2026}
}

@inproceedings{saxena2026revisiting,
  title={Revisiting Incremental Skip-gram for Dynamic Network Embedding},
  author={Saxena, Akrati and Has, Ella},
  booktitle={Proceedings of the 4th ACM Conference on Reproducibility and Replicability},
  pages={270--276},
  year={2026}
}

@article{mallick2026llms,
  title={LLMs for Social Network Modeling: From Network Generation to Dynamic Processes},
  author={Mallick, Shikha and Thomo, Alex and Saxena, Akrati},
  journal={arXiv preprint arXiv:2609.08049},
  year={2026}
}

@article{saxena2022nodesim,
  title={Nodesim: node similarity based network embedding for diverse link prediction},
  author={Saxena, Akrati and Fletcher, George and Pechenizkiy, Mykola},
  journal={EPJ Data Science},
  volume={11},
  number={1},
  pages={24},
  year={2022},
  publisher={Springer}
}

@article{rao2026fraud,
  title={Fraud rings detection in weighted transaction networks with multiple attributes using Spark GraphFrames},
  author={Rao, T Ramalingeswara and Pandey, Pradumn Kumar and Saxena, Akrati},
  journal={International Journal of Data Science and Analytics},
  volume={22},
  number={1},
  pages={363},
  year={2026},
  publisher={Springer}
}

@article{miller2022community,
  title={A community-guided approach for dark network disruption},
  author={Miller, Ryan and Saxena, Akrati and Gera, Ralucca},
  journal={Military Operations Research},
  volume={27},
  number={1},
  pages={23--44},
  year={2022},
  publisher={JSTOR}
}

@article{gajane2022survey,
  title={Survey on fair reinforcement learning: Theory and practice},
  author={Gajane, Pratik and Saxena, Akrati and Tavakol, Maryam and Fletcher, George and Pechenizkiy, Mykola},
  journal={arXiv preprint arXiv:2205.10032},
  year={2022}
}

@article{saxena2020centrality,
  title={Centrality measures in complex networks: A survey},
  author={Saxena, Akrati and Iyengar, Sudarshan},
  journal={arXiv preprint arXiv:2011.07190},
  year={2020}
}

@article{has2026fairness,
  title={Fairness-Aware Network Embeddings: Methods, Applications, and Challenges},
  author={Has, Ella and Yadav, Harshith Kumar and Dixit, Gaurav and Pechenizkiy, Mykola and Saxena, Akrati},
  journal={arXiv preprint arXiv:2608.19381},
  year={2026}
}

@article{saxena2024fairsna,
  title={Fairsna: Algorithmic fairness in social network analysis},
  author={Saxena, Akrati and Fletcher, George and Pechenizkiy, Mykola},
  journal={ACM Computing Surveys},
  volume={56},
  number={8},
  pages={1--45},
  year={2024},
  publisher={ACM, New York, NY}
}

@incollection{saxena2021fake,
  title={Fake news propagation and mitigation techniques: A survey},
  author={Saxena, Akrati and Saxena, Pratishtha and Reddy, Harita},
  booktitle={Principles of Social Networking: The New Horizon and Emerging Challenges},
  pages={355--386},
  year={2021},
  publisher={Springer}
}

@misc{singh2026afim,
      title={Algorithmic Fairness for Influence Maximization: A Survey of Models, Metrics, and Optimization Techniques}, 
      author={Shashank Sheshar Singh and Sunil Kumar Meena and Kuldeep Singh and Akrati Saxena},
      year={2026},
      eprint={2610.33034},
      archivePrefix={arXiv},
      primaryClass={cs.SI},
      url={https://arxiv.org/abs/2610.33034} 
}

@ARTICLE{8633948,
  author={Ye, Hao and Li, Geoffrey Ye and Juang, Biing-Hwang Fred},
  journal={IEEE Transactions on Vehicular Technology}, 
  title={Deep Reinforcement Learning Based Resource Allocation for V2V Communications}, 
  year={2019},
  volume={68},
  number={4},
  pages={3163-3173},
  doi={10.1109/TVT.2019.2897134}}

@ARTICLE{8807386,
  author={Cui, Jingjing and Liu, Yuanwei and Nallanathan, Arumugam},
  journal={IEEE Transactions on Wireless Communications}, 
  title={Multi-Agent Reinforcement Learning-Based Resource Allocation for UAV Networks}, 
  year={2020},
  volume={19},
  number={2},
  pages={729-743},
  doi={10.1109/TWC.2019.2935201}}

@ARTICLE{10697115,
  author={Ji, Maoxin and Wu, Qiong and Fan, Pingyi and Cheng, Nan and Chen, Wen and Wang, Jiangzhou and Letaief, Khaled B.},
  journal={IEEE Internet of Things Journal}, 
  title={Graph Neural Networks and Deep Reinforcement Learning-Based Resource Allocation for V2X Communications}, 
  year={2025},
  volume={12},
  number={4},
  pages={3613-3628},
  doi={10.1109/JIOT.2024.3469547}}

@article{zhao2020graph,
  title={A graph convolutional network-based deep reinforcement learning approach for resource allocation in a cognitive radio network},
  author={Zhao, Di and Qin, Hao and Song, Bin and Han, Beichen and Du, Xiaojiang and Guizani, Mohsen},
  journal={sensors},
  volume={20},
  number={18},
  pages={5216},
  year={2020},
  publisher={MDPI}
}

@ARTICLE{10044184,
  author={Wang, Dan and Bai, Yalu and Huang, Gang and Song, Bin and Yu, F. Richard},
  journal={IEEE Internet of Things Journal}, 
  title={Cache-Aided MEC for IoT: Resource Allocation Using Deep Graph Reinforcement Learning}, 
  year={2023},
  volume={10},
  number={13},
  pages={11486-11496}
  }

@ARTICLE{8993737,
  author={Nakashima, Kota and Kamiya, Shotaro and Ohtsu, Kazuki and Yamamoto, Koji and Nishio, Takayuki and Morikura, Masahiro},
  journal={IEEE Access}, 
  title={Deep Reinforcement Learning-Based Channel Allocation for Wireless LANs With Graph Convolutional Networks}, 
  year={2020},
  volume={8},
  number={},
  pages={31823-31834}
  }

@article{agila2024resource,
  title={Resource allocation with graph neural networks-multi agent reinforcement learning for 6G HetNets},
  author={Agila, Ramiro and Estrada, Rebeca and Rohoden, Katty},
  journal={Procedia Computer Science},
  volume={241},
  pages={24--31},
  year={2024},
  publisher={Elsevier}
}

@ARTICLE{10829721,
  author={Nie, Mingshuo and Chen, Dongming and Wang, Dongqi and Chen, Huilin},
  journal={IEEE Transactions on Network Science and Engineering}, 
  title={Local Optimization Policy for Link Prediction via Reinforcement Learning}, 
  year={2025},
  volume={12},
  number={2},
  pages={1224-1236},
  doi={10.1109/TNSE.2025.3526340}}

@INPROCEEDINGS{9413413,
  author={Tao, Ye and Li, Ying and Wu, Zhonghai},
  booktitle={ICASSP 2021 - 2021 IEEE International Conference on Acoustics, Speech and Signal Processing (ICASSP)}, 
  title={Temporal Link Prediction Via Reinforcement Learning}, 
  year={2021},
  volume={},
  number={},
  pages={3470-3474},
  doi={10.1109/ICASSP39728.2021.9413413}}

@INPROCEEDINGS{8695558,
  author={Chen, Heng and Li, Guanyu and Sun, Yunhao and Jiang, Wei and Chen, Xinying},
  booktitle={2018 11th International Symposium on Computational Intelligence and Design (ISCID)}, 
  title={A Multi-Hop Link Prediction Approach Based on Reinforcement Learning in Knowledge Graphs}, 
  year={2018},
  volume={01},
  number={},
  pages={165-169}
  }

@article{speranskaya2022reinform,
  title={ReInform: Selecting paths with reinforcement learning for contextualized link prediction},
  author={Speranskaya, Marina and Methias, Sameh and Roth, Benjamin},
  journal={arXiv preprint arXiv:2211.10688},
  year={2022}
}

@ARTICLE{10530435,
  author={Yang, Liping and Liu, Hongbo and Sun, Daoqiang and McLoone, Seán and Liu, Kai and Philip Chen, C. L.},
  journal={IEEE Transactions on Neural Networks and Learning Systems}, 
  title={Robust Temporal Link Prediction in Dynamic Complex Networks via Stable Gated Models With Reinforcement Learning}, 
  year={2025},
  volume={36},
  number={4},
  pages={6095-6106},
  doi={10.1109/TNNLS.2024.3398253}}

@article{chen2022rlpath,
  title={RLPath: a knowledge graph link prediction method using reinforcement learning based attentive relation path searching and representation learning},
  author={Chen, Ling and Cui, Jun and Tang, Xing and Qian, Yuntao and Li, Yansheng and Zhang, Yongjun},
  journal={Applied Intelligence},
  volume={52},
  number={4},
  pages={4715--4726},
  year={2022},
  publisher={Springer}
}

@article{wang2026temporal,
  title={Temporal influence maximization via continuous-time graph neural networks and deep reinforcement learning},
  author={Wang, Yong and Alawad, Mohamad A and Alfilh, Raed HC and Singh Sawaran Singh, Narinderjit},
  journal={Scientific Reports},
  volume={16},
  number={1},
  pages={8987},
  year={2026},
  publisher={Nature Publishing Group UK London}
}

@article{yang2026deep,
  title={A deep reinforcement learning framework for influence maximization problem on large-scale social networks},
  author={Yang, Fang and Wang, Yifan and Shu, Nina and Du, Xingkui and Teng, Xiangyi and Liu, Jing},
  journal={Scientific Reports},
  volume={16},
  number={1},
  pages={11515},
  year={2026},
  publisher={Nature Publishing Group UK London}
}

@article{dizaji2024influence,
  title={Influence maximization in dynamic networks using reinforcement learning},
  author={Dizaji, S Haleh S and Patil, Kishor and Avrachenkov, Konstantin},
  journal={SN Computer Science},
  volume={5},
  number={1},
  pages={169},
  year={2024},
  publisher={Springer}
}

@inproceedings{wang2021reinforcement,
  title={A reinforcement learning model for influence maximization in social networks},
  author={Wang, Chao and Liu, Yiming and Gao, Xiaofeng and Chen, Guihai},
  booktitle={International Conference on Database Systems for Advanced Applications},
  pages={701--709},
  year={2021},
  organization={Springer}
}

@article{zhu2025bigdn,
  title={Bigdn: An end-to-end influence maximization framework based on deep reinforcement learning and graph neural networks},
  author={Zhu, Wenlong and Zhang, Kaijing and Zhong, Jiahui and Hou, Chengle and Ji, Jie},
  journal={Expert systems with applications},
  volume={270},
  pages={126384},
  year={2025},
  publisher={Elsevier}
}

@article{zhang2025beyond,
  title={Beyond binary opinions: A deep reinforcement learning-based approach to uncertainty-aware competitive influence maximization},
  author={Zhang, Qi and Chen, Dian and Kaplan, Lance M and J{\o}sang, Audun and Jeong, Dong Hyun and Chen, Feng and Cho, Jin-Hee},
  journal={IEEE Transactions on Network Science and Engineering},
  year={2025},
  publisher={IEEE}
}

@article{xu2025influence,
  title={Influence maximization in hypergraphs based on evolutionary deep reinforcement learning},
  author={Xu, Long and Ma, Lijia and Lin, Qiuzhen and Li, Lingjie and Gong, Maoguo and Li, Jianqiang},
  journal={Information Sciences},
  volume={698},
  pages={121764},
  year={2025},
  publisher={Elsevier}
}

@article{ali2022leveraging,
  title={Leveraging transfer learning in reinforcement learning to tackle competitive influence maximization},
  author={Ali, Khurshed and Wang, Chih-Yu and Chen, Yi-Shin},
  journal={Knowledge and Information Systems},
  volume={64},
  number={8},
  pages={2059--2090},
  year={2022},
  publisher={Springer}
}

@article{saxena2026dq4fairim,
  title={DQ4FairIM: Fairness-Aware Influence Maximization Using Deep Reinforcement Learning},
  author={Saxena, Akrati and Yadav, Harshith Kumar and Rutten, Bart and Jha, Shashi Shekhar},
  journal={IEEE Transactions on Computational Social Systems},
  year={2026},
  publisher={IEEE}
}

@inproceedings{ali2018boosting,
  title={Boosting reinforcement learning in competitive influence maximization with transfer learning},
  author={Ali, Khurshed and Wang, Chih-Yu and Chen, Yi-Shin},
  booktitle={2018 IEEE/WIC/ACM International Conference on Web Intelligence (WI)},
  pages={395--400},
  year={2018},
  organization={IEEE}
}

@inproceedings{huang2024solving,
  title={Solving the influence maximization problem via a deep-reinforcement-learning-guided evolutionary approach},
  author={Huang, Jing and Wang, Shuai and Xia, Chenglin and Yang, Yuan and Wang, Weilu},
  booktitle={2024 6th International Conference on Data-driven Optimization of Complex Systems (DOCS)},
  pages={150--155},
  year={2024},
  organization={IEEE}
}

@article{jiang2024unraveling,
  title={Unraveling human social behavior motivations via inverse reinforcement learning-based link prediction: X. Jiang et al.},
  author={Jiang, Xin and Liu, Hongbo and Yang, Liping and Zhang, Bo and Ward, Tomas E and Sn{\'a}{\v{s}}el, V{\'a}clav},
  journal={Computing},
  volume={106},
  number={6},
  pages={1963--1986},
  year={2024},
  publisher={Springer}
}

@article{guo2025g1,
  title={G1: Teaching llms to reason on graphs with reinforcement learning},
  author={Guo, Xiaojun and Li, Ang and Wang, Yifei and Jegelka, Stefanie and Wang, Yisen},
  journal={arXiv preprint arXiv:2505.18499},
  year={2025}
}

@inproceedings{wu2025graph,
  title={Graph-r1: Incentivizing the zero-shot graph learning capability in llms via explicit reasoning},
  author={Wu, Yicong and Lu, Guangyue and Zuo, Yuan and Zhang, Huarong and Wu, Junjie},
  booktitle={Proceedings of the 2025 Conference on Empirical Methods in Natural Language Processing},
  pages={23920--23938},
  year={2025}
}

@article{ding2025self,
  title={Self-Exploring Language Models for Explainable Link Forecasting on Temporal Graphs via Reinforcement Learning},
  author={Ding, Zifeng and Huang, Shenyang and Cao, Zeyu and Kondrup, Emma and Yang, Zachary and Huang, Xingyue and Sui, Yuan and Yuan, Zhangdie and Zhu, Yuqicheng and Hu, Xianglong and others},
  journal={arXiv preprint arXiv:2509.00975},
  year={2025}
}

@inproceedings{yan2025rlkgf,
  title={RLKGF: Reinforcement learning from knowledge graph feedback without human annotations},
  author={Yan, Lian and Tang, Chen and Guan, Yi and Wang, Haotian and Wang, Songyuan and Liu, Haifeng and Yang, Yang and Jiang, Jingchi},
  booktitle={Findings of the Association for Computational Linguistics: ACL 2025},
  pages={6619--6633},
  year={2025}
}

@inproceedings{coppolillo2025engagement,
  title={Engagement-driven content generation with large language models},
  author={Coppolillo, Erica and Cinus, Federico and Minici, Marco and Bonchi, Francesco and Manco, Giuseppe},
  booktitle={Proceedings of the 31st ACM SIGKDD Conference on Knowledge Discovery and Data Mining V. 2},
  pages={369--379},
  year={2025}
}

@article{jin2024synthetic,
  title={Synthetic social media influence experimentation via an agentic reinforcement learning large language model bot},
  author={Jin, Bailu and Guo, Weisi},
  journal={arXiv preprint arXiv:2411.19635},
  year={2024}
}

@inproceedings{10.1145/956863.956972,
author = {Liben-Nowell, David and Kleinberg, Jon},
title = {The link prediction problem for social networks},
year = {2003},
isbn = {1581137230},
publisher = {Association for Computing Machinery},
address = {New York, NY, USA},
url = {https://doi.org/10.1145/956863.956972},
doi = {10.1145/956863.956972},
booktitle = {Proceedings of the Twelfth International Conference on Information and Knowledge Management},
pages = {556–559},
numpages = {4},
location = {New Orleans, LA, USA},
series = {CIKM '03}
}

@inproceedings{10.1145/1281192.1281239,
author = {Leskovec, Jure and Krause, Andreas and Guestrin, Carlos and Faloutsos, Christos and VanBriesen, Jeanne and Glance, Natalie},
title = {Cost-effective outbreak detection in networks},
year = {2007},
isbn = {9781595936097},
publisher = {Association for Computing Machinery},
address = {New York, NY, USA},
url = {https://doi.org/10.1145/1281192.1281239},
doi = {10.1145/1281192.1281239},
booktitle = {Proceedings of the 13th ACM SIGKDD International Conference on Knowledge Discovery and Data Mining},
pages = {420–429},
numpages = {10},
location = {San Jose, California, USA},
series = {KDD '07}
}

@inbook{doi:10.1137/1.9781611973402.70,
author = {Christian Borgs and Michael Brautbar and Jennifer Chayes and Brendan Lucier},
title = {Maximizing Social Influence in Nearly Optimal Time},
booktitle = {Proceedings of the 2014  Annual ACM-SIAM Symposium on Discrete Algorithms (SODA)},
chapter = {},
pages = {946-957},
doi = {10.1137/1.9781611973402.70},
URL = {https://epubs.siam.org/doi/abs/10.1137/1.9781611973402.70},
eprint = {https://epubs.siam.org/doi/pdf/10.1137/1.9781611973402.70}
}

@inproceedings{10.1145/2723372.2723734,
author = {Tang, Youze and Shi, Yanchen and Xiao, Xiaokui},
title = {Influence Maximization in Near-Linear Time: A Martingale Approach},
year = {2015},
isbn = {9781450327589},
publisher = {Association for Computing Machinery},
address = {New York, NY, USA},
url = {https://doi.org/10.1145/2723372.2723734},
doi = {10.1145/2723372.2723734},
booktitle = {Proceedings of the 2015 ACM SIGMOD International Conference on Management of Data},
pages = {1539–1554},
numpages = {16},
location = {Melbourne, Victoria, Australia},
series = {SIGMOD '15}
}

@inproceedings{10.1145/3183713.3183749,
author = {Tang, Jing and Tang, Xueyan and Xiao, Xiaokui and Yuan, Junsong},
title = {Online Processing Algorithms for Influence Maximization},
year = {2018},
isbn = {9781450347037},
publisher = {Association for Computing Machinery},
address = {New York, NY, USA},
url = {https://doi.org/10.1145/3183713.3183749},
doi = {10.1145/3183713.3183749},
booktitle = {Proceedings of the 2018 International Conference on Management of Data},
pages = {991–1005},
numpages = {15},
location = {Houston, TX, USA},
series = {SIGMOD '18}
}

@inproceedings{10.1145/2882903.2915207,
author = {Nguyen, Hung T. and Thai, My T. and Dinh, Thang N.},
title = {Stop-and-Stare: Optimal Sampling Algorithms for Viral Marketing in Billion-scale Networks},
year = {2016},
isbn = {9781450335317},
publisher = {Association for Computing Machinery},
address = {New York, NY, USA},
url = {https://doi.org/10.1145/2882903.2915207},
doi = {10.1145/2882903.2915207},
booktitle = {Proceedings of the 2016 International Conference on Management of Data},
pages = {695–710},
numpages = {16},
location = {San Francisco, California, USA},
series = {SIGMOD '16}
}

@inproceedings{NEURIPS2021_58ec72df,
 author = {Peng, Binghui},
 booktitle = {Advances in Neural Information Processing Systems},
 editor = {M. Ranzato and A. Beygelzimer and Y. Dauphin and P.S. Liang and J. Wortman Vaughan},
 pages = {10718--10731},
 publisher = {Curran Associates, Inc.},
 title = {Dynamic influence maximization},
 volume = {34},
 year = {2021}
}

@inproceedings{chen2016robust,
  title={Robust influence maximization},
  author={Chen, Wei and Lin, Tian and Tan, Zihan and Zhao, Mingfei and Zhou, Xuren},
  booktitle={Proceedings of the 22nd ACM SIGKDD international conference on Knowledge discovery and data mining},
  pages={795--804},
  year={2016}
}

@inproceedings{NIPS2017_d9896106,
 author = {Khalil, Elias and Dai, Hanjun and Zhang, Yuyu and Dilkina, Bistra and Song, Le},
 booktitle = {Advances in Neural Information Processing Systems},
 editor = {I. Guyon and U. Von Luxburg and S. Bengio and H. Wallach and R. Fergus and S. Vishwanathan and R. Garnett},
 pages = {},
 publisher = {Curran Associates, Inc.},
 title = {Learning Combinatorial Optimization Algorithms over Graphs},
 volume = {30},
 year = {2017}
}

@Article{Fan2020,
author={Fan, Changjun
and Zeng, Li
and Sun, Yizhou
and Liu, Yang-Yu},
title={Finding key players in complex networks through deep reinforcement learning},
journal={Nature Machine Intelligence},
year={2020},
month={Jun},
day={01},
volume={2},
number={6},
pages={317-324},
issn={2522-5839}
}

@InProceedings{pmlr-v48-daib16,
  title = 	 {Discriminative Embeddings of Latent Variable Models for Structured Data},
  author = 	 {Dai, Hanjun and Dai, Bo and Song, Le},
  booktitle = 	 {Proceedings of The 33rd International Conference on Machine Learning},
  pages = 	 {2702--2711},
  year = 	 {2016},
  editor = 	 {Balcan, Maria Florina and Weinberger, Kilian Q.},
  volume = 	 {48},
  series = 	 {Proceedings of Machine Learning Research},
  address = 	 {New York, New York, USA},
  month = 	 {20--22 Jun},
  publisher =    {PMLR},
  url = 	 {https://proceedings.mlr.press/v48/daib16.html}
}

@inproceedings{NIPS2017_5dd9db5e,
 author = {Hamilton, Will and Ying, Zhitao and Leskovec, Jure},
 booktitle = {Advances in Neural Information Processing Systems},
 editor = {I. Guyon and U. Von Luxburg and S. Bengio and H. Wallach and R. Fergus and S. Vishwanathan and R. Garnett},
 pages = {},
 publisher = {Curran Associates, Inc.},
 title = {Inductive Representation Learning on Large Graphs},
 volume = {30},
 year = {2017}
}

@inproceedings{DBLP:conf/iclr/VelickovicCCRLB18,
  author       = {Petar Velickovic and
                  Guillem Cucurull and
                  Arantxa Casanova and
                  Adriana Romero and
                  Pietro Li{\`{o}} and
                  Yoshua Bengio},
  title        = {Graph Attention Networks},
  booktitle    = {6th International Conference on Learning Representations, {ICLR} 2018,
                  Vancouver, BC, Canada, April 30 - May 3, 2018, Conference Track Proceedings},
  publisher    = {OpenReview.net},
  year         = {2018}
}

@inproceedings{DBLP:conf/iclr/KipfW17,
  author       = {Thomas N. Kipf and
                  Max Welling},
  title        = {Semi-Supervised Classification with Graph Convolutional Networks},
  booktitle    = {5th International Conference on Learning Representations, {ICLR} 2017,
                  Toulon, France, April 24-26, 2017, Conference Track Proceedings},
  publisher    = {OpenReview.net},
  year         = {2017}
}

@ARTICLE{10121200,
  author={Nie, Mingshuo and Chen, Dongming and Wang, Dongqi},
  journal={IEEE Transactions on Emerging Topics in Computational Intelligence}, 
  title={Reinforcement Learning on Graphs: A Survey}, 
  year={2023},
  volume={7},
  number={4},
  pages={1065-1082},
  doi={10.1109/TETCI.2022.3222545}}

@article{CHEN2023110335,
title = {Deep reinforcement learning in recommender systems: A survey and new perspectives},
journal = {Knowledge-Based Systems},
volume = {264},
pages = {110335},
year = {2023},
issn = {0950-7051},
doi = {https://doi.org/10.1016/j.knosys.2023.110335},
url = {https://www.sciencedirect.com/science/article/pii/S0950705123000850},
author = {Xiaocong Chen and Lina Yao and Julian McAuley and Guanglin Zhou and Xianzhi Wang}
}

@ARTICLE{8103164,
  author={Arulkumaran, Kai and Deisenroth, Marc Peter and Brundage, Miles and Bharath, Anil Anthony},
  journal={IEEE Signal Processing Magazine}, 
  title={Deep Reinforcement Learning: A Brief Survey}, 
  year={2017},
  volume={34},
  number={6},
  pages={26-38},
  doi={10.1109/MSP.2017.2743240}}

@Article{Peng2021,
author={Peng, Yun
and Choi, Byron
and Xu, Jianliang},
title={Graph Learning for Combinatorial Optimization: A Survey of State-of-the-Art},
journal={Data Science and Engineering},
year={2021},
month={Jun},
day={01},
volume={6},
number={2},
pages={119-141},
issn={2364-1541}
}

@Article{math14142538,
AUTHOR = {Wei, Shengyun and Huang, Chuibing and Wang, Zhenyi and Wang, Yang and Kong, Dekang and Mi, Haibo and Sun, Zhaolong},
TITLE = {Deep Reinforcement Learning for Combinatorial Optimization Problems: A Challenge-Driven Methodology and Systematic Review},
JOURNAL = {Mathematics},
VOLUME = {14},
YEAR = {2026},
NUMBER = {14},
ARTICLE-NUMBER = {2538},
ISSN = {2227-7390}
}

@inproceedings{NEURIPS2020_e7532dbe,
 author = {Manchanda, Sahil and MITTAL, AKASH and Dhawan, Anuj and Medya, Sourav and Ranu, Sayan and Singh, Ambuj},
 booktitle = {Advances in Neural Information Processing Systems},
 editor = {H. Larochelle and M. Ranzato and R. Hadsell and M.F. Balcan and H. Lin},
 pages = {20000--20011},
 publisher = {Curran Associates, Inc.},
 title = {GCOMB: Learning Budget-constrained Combinatorial Algorithms over Billion-sized Graphs},
 volume = {33},
 year = {2020}
}

@article{JMLR:v21:20-081,
  author  = {Tabish Rashid and Mikayel Samvelyan and Christian Schroeder de Witt and Gregory Farquhar and Jakob Foerster and Shimon Whiteson},
  title   = {Monotonic Value Function Factorisation for Deep Multi-Agent Reinforcement Learning},
  journal = {Journal of Machine Learning Research},
  year    = {2020},
  volume  = {21},
  number  = {178},
  pages   = {1--51}
}

@inproceedings{das2018go,
title={Go for a Walk and Arrive at the Answer: Reasoning Over Paths in Knowledge Bases using Reinforcement Learning},
author={Rajarshi Das and Shehzaad Dhuliawala and Manzil Zaheer and Luke Vilnis and Ishan Durugkar and Akshay Krishnamurthy and Alex Smola and Andrew McCallum},
booktitle={International Conference on Learning Representations},
year={2018}
}

@article{bordes2013translating,
  title={Translating embeddings for modeling multi-relational data},
  author={Bordes, Antoine and Usunier, Nicolas and Garcia-Duran, Alberto and Weston, Jason and Yakhnenko, Oksana},
  journal={Advances in neural information processing systems},
  volume={26},
  year={2013}
}

@inproceedings{gilmer2017neural,
  title={Neural message passing for quantum chemistry},
  author={Gilmer, Justin and Schoenholz, Samuel S and Riley, Patrick F and Vinyals, Oriol and Dahl, George E},
  booktitle={International conference on machine learning},
  pages={1263--1272},
  year={2017},
  organization={Pmlr}
}

@article{hamilton2017representation,
  title={Representation learning on graphs: Methods and applications},
  author={Hamilton, William L and Ying, Rex and Leskovec, Jure},
  journal={arXiv preprint arXiv:1709.05584},
  year={2017}
}

@article{mikolov2013efficient,
  title={Efficient estimation of word representations in vector space},
  author={Mikolov, Tomas and Chen, Kai and Corrado, Greg and Dean, Jeffrey},
  journal={arXiv preprint arXiv:1301.3781},
  year={2013}
}

@article{sutton1999policy,
  title={Policy gradient methods for reinforcement learning with function approximation},
  author={Sutton, Richard S and McAllester, David and Singh, Satinder and Mansour, Yishay},
  journal={Advances in neural information processing systems},
  volume={12},
  year={1999}
}

@inproceedings{mnih2016asynchronous,
  title={Asynchronous methods for deep reinforcement learning},
  author={Mnih, Volodymyr and Badia, Adria Puigdomenech and Mirza, Mehdi and Graves, Alex and Lillicrap, Timothy and Harley, Tim and Silver, David and Kavukcuoglu, Koray},
  booktitle={International conference on machine learning},
  pages={1928--1937},
  year={2016},
  organization={PmLR}
}

@inproceedings{grover2016node2vec,
  title={node2vec: Scalable feature learning for networks},
  author={Grover, Aditya and Leskovec, Jure},
  booktitle={Proceedings of the 22nd ACM SIGKDD international conference on Knowledge discovery and data mining},
  pages={855--864},
  year={2016}
}

@article{konda1999actor,
  title={Actor-critic algorithms},
  author={Konda, Vijay and Tsitsiklis, John},
  journal={Advances in neural information processing systems},
  volume={12},
  year={1999}
}

@article{schulman2017proximal,
  title={Proximal policy optimization algorithms},
  author={Schulman, John and Wolski, Filip and Dhariwal, Prafulla and Radford, Alec and Klimov, Oleg},
  journal={arXiv preprint arXiv:1707.06347},
  year={2017}
}

@inproceedings{schulman2015trust,
  title={Trust region policy optimization},
  author={Schulman, John and Levine, Sergey and Abbeel, Pieter and Jordan, Michael and Moritz, Philipp},
  booktitle={International conference on machine learning},
  pages={1889--1897},
  year={2015},
  organization={Pmlr}
}

@article{schaul2015prioritized,
  title={Prioritized experience replay},
  author={Schaul, Tom and Quan, John and Antonoglou, Ioannis and Silver, David},
  journal={arXiv preprint arXiv:1511.05952},
  year={2015}
  }

@inproceedings{wang2016dueling,
  title={Dueling network architectures for deep reinforcement learning},
  author={Wang, Ziyu and Schaul, Tom and Hessel, Matteo and Hasselt, Hado and Lanctot, Marc and Freitas, Nando},
  booktitle={International conference on machine learning},
  pages={1995--2003},
  year={2016},
  organization={PMLR}
}

@article{williams1992simple,
  title={Simple statistical gradient-following algorithms for connectionist reinforcement learning},
  author={Williams, Ronald J},
  journal={Machine learning},
  volume={8},
  number={3},
  pages={229--256},
  year={1992},
  publisher={Springer}
}

@article{lyu2019advances,
  title={Advances in neural information processing systems},
  author={Lyu, He and Sha, Ningyu and Qin, Shuyang and Yan, Ming and Xie, Yuying and Wang, Rongrong},
  journal={Advances in neural information processing systems},
  volume={32},
  year={2019}
}

@article{mnih2015human,
  title={Human-level control through deep reinforcement learning},
  author={Mnih, Volodymyr and Kavukcuoglu, Koray and Silver, David and Rusu, Andrei A and Veness, Joel and Bellemare, Marc G and Graves, Alex and Riedmiller, Martin and Fidjeland, Andreas K and Ostrovski, Georg and others},
  journal={nature},
  volume={518},
  number={7540},
  pages={529--533},
  year={2015},
  publisher={Nature Publishing Group UK, London}
}

@article{watkins1992q,
  title={Q-learning},
  author={Watkins, Christopher JCH and Dayan, Peter},
  journal={Machine learning},
  volume={8},
  number={3},
  pages={279--292},
  year={1992},
  publisher={Springer}
}

@article{wu2020comprehensive,
  title={A comprehensive survey on graph neural networks},
  author={Wu, Zonghan and Pan, Shirui and Chen, Fengwen and Long, Guodong and Zhang, Chengqi and Yu, Philip S},
  journal={IEEE transactions on neural networks and learning systems},
  volume={32},
  number={1},
  pages={4--24},
  year={2020},
  publisher={IEEE}
}

@article{zhou2020graph,
  title={Graph neural networks: A review of methods and applications},
  author={Zhou, Jie and Cui, Ganqu and Hu, Shengding and Zhang, Zhengyan and Yang, Cheng and Liu, Zhiyuan and Wang, Lifeng and Li, Changcheng and Sun, Maosong},
  journal={AI open},
  volume={1},
  pages={57--81},
  year={2020},
  publisher={Elsevier}
}

@article{scarselli2008graph,
  title={The graph neural network model},
  author={Scarselli, Franco and Gori, Marco and Tsoi, Ah Chung and Hagenbuchner, Markus and Monfardini, Gabriele},
  journal={IEEE transactions on neural networks},
  volume={20},
  number={1},
  pages={61--80},
  year={2008},
  publisher={IEEE}
}

@inproceedings{xiong-etal-2017-deeppath,
    title = "{D}eep{P}ath: A Reinforcement Learning Method for Knowledge Graph Reasoning",
    author = "Xiong, Wenhan  and
      Hoang, Thien  and
      Wang, William Yang",
    editor = "Palmer, Martha  and
      Hwa, Rebecca  and
      Riedel, Sebastian",
    booktitle = "Proceedings of the 2017 Conference on Empirical Methods in Natural Language Processing",
    month = sep,
    year = "2017",
    address = "Copenhagen, Denmark",
    publisher = "Association for Computational Linguistics",
    pages = "564--573"
}

@INPROCEEDINGS{8637433,
  author={Li, Zixuan and Jin, Xiaolong and Guan, Saiping and Wang, Yuanzhuo and Cheng, Xueqi},
  booktitle={2018 IEEE International Conference on Data Mining Workshops (ICDMW)}, 
  title={Path Reasoning over Knowledge Graph: A Multi-agent and Reinforcement Learning Based Method}, 
  year={2018},
  volume={},
  number={},
  pages={929-936}
  }

@article{AHMAD2025125393,
title = {A learning-based influence maximization framework for complex networks via K-core hierarchies and reinforcement learning},
journal = {Expert Systems with Applications},
volume = {259},
pages = {125393},
year = {2025},
issn = {0957-4174},
doi = {https://doi.org/10.1016/j.eswa.2024.125393},
url = {https://www.sciencedirect.com/science/article/pii/S0957417424022607},
author = {Waseem Ahmad and Bang Wang}
}

@article{MUNIKOTI2024104900,
title = {GraMeR: Graph Meta Reinforcement learning for multi-objective influence maximization},
journal = {Journal of Parallel and Distributed Computing},
volume = {192},
pages = {104900},
year = {2024},
issn = {0743-7315},
doi = {https://doi.org/10.1016/j.jpdc.2024.104900},
url = {https://www.sciencedirect.com/science/article/pii/S0743731524000649},
author = {Sai Munikoti and Balasubramaniam Natarajan and Mahantesh Halappanavar}
}

@inproceedings{ali2021nedrl,
  title={NEDRL-CIM: Network embedding meets deep reinforcement learning to tackle competitive influence maximization on evolving social networks},
  author={Ali, Khurshed and Wang, Chih-Yu and Yeh, Mi-Yen and Li, Cheng-Te and Chen, Yi-Shin},
  booktitle={2021 IEEE 8th international conference on data science and advanced analytics (DSAA)},
  pages={1--9},
  year={2021},
  organization={IEEE}
}

@article{wu2023modeling,
  title={Modeling and maximizing information diffusion over hypergraphs based on deep reinforcement learning},
  author={Wu, Jie and Li, Dong},
  journal={Physica A: Statistical Mechanics and its Applications},
  volume={629},
  pages={129193},
  year={2023},
  publisher={Elsevier}
}

@book{newman2018networks,
  title={Networks},
  author={Newman, Mark},
  year={2018},
  publisher={Oxford university press}
}

@book{sutton1998reinforcement,
  title={Reinforcement learning: An introduction},
  author={Sutton, Richard S and Barto, Andrew G},
  volume={1},
  number={1},
  year={1998},
  publisher={MIT press Cambridge}
}

@article{cui2018survey,
  title={A survey on network embedding},
  author={Cui, Peng and Wang, Xiao and Pei, Jian and Zhu, Wenwu},
  journal={IEEE transactions on knowledge and data engineering},
  volume={31},
  number={5},
  pages={833--852},
  year={2018},
  publisher={IEEE}
}

@article{hady2025multi,
  title={Multi-agent reinforcement learning for resources allocation optimization: a survey},
  author={Hady, Mohamad A and Hu, Siyi and Pratama, Mahardhika and Cao, Zehong and Kowalczyk, Ryszard},
  journal={Artificial Intelligence Review},
  volume={58},
  number={11},
  pages={354},
  year={2025},
  publisher={Springer}
}

@inproceedings{NEURIPS2020_2c6a0bae,
 author = {Vieillard, Nino and Pietquin, Olivier and Geist, Matthieu},
 booktitle = {Advances in Neural Information Processing Systems},
 editor = {H. Larochelle and M. Ranzato and R. Hadsell and M.F. Balcan and H. Lin},
 pages = {4235--4246},
 publisher = {Curran Associates, Inc.},
 title = {Munchausen Reinforcement Learning},
 volume = {33},
 year = {2020}
}

@article{10.1145/3388924,
author = {Huang, Jie and Chen, Chuan and Ye, Fanghua and Hu, Weibo and Zheng, Zibin},
title = {Nonuniform Hyper-Network Embedding with Dual Mechanism},
year = {2020},
issue_date = {July 2020},
publisher = {Association for Computing Machinery},
address = {New York, NY, USA},
volume = {38},
number = {3},
issn = {1046-8188},
url = {https://doi.org/10.1145/3388924},
doi = {10.1145/3388924},
journal = {ACM Trans. Inf. Syst.},
month = may,
articleno = {28},
numpages = {18}
}

@InProceedings{pmlr-v80-haarnoja18b,
  title = 	 {Soft Actor-Critic: Off-Policy Maximum Entropy Deep Reinforcement Learning with a Stochastic Actor},
  author =       {Haarnoja, Tuomas and Zhou, Aurick and Abbeel, Pieter and Levine, Sergey},
  booktitle = 	 {Proceedings of the 35th International Conference on Machine Learning},
  pages = 	 {1861--1870},
  year = 	 {2018},
  editor = 	 {Dy, Jennifer and Krause, Andreas},
  volume = 	 {80},
  series = 	 {Proceedings of Machine Learning Research},
  month = 	 {10--15 Jul},
  publisher =    {PMLR}
}

@inproceedings{ni2025slrl,
  title={SLRL: semi-supervised local community detection based on reinforcement learning},
  author={Ni, Li and Ye, Rui and Luo, Wenjian and Zhang, Yiwen and Zhang, Lei and Sheng, Victor S},
  booktitle={Proceedings of the AAAI Conference on Artificial Intelligence},
  volume={39},
  number={1},
  pages={631--639},
  year={2025}
}

@article{kdcq-qfww,
  title = {$Q$-learning-based community detection algorithm},
  author = {Chen, Xiaoyu and Gao, Xingbao},
  journal = {Phys. Rev. E},
  volume = {113},
  issue = {3},
  pages = {034302},
  numpages = {19},
  year = {2026},
  month = {Mar},
  publisher = {American Physical Society}
}

@INPROCEEDINGS{9308197,
  author={Paim, Eduardo C. and Bazzan, Ana L. C. and Chira, Camelia},
  booktitle={2020 IEEE Symposium Series on Computational Intelligence (SSCI)}, 
  title={Detecting Communities in Networks: a Decentralized Approach Based on Multiagent Reinforcement Learning}, 
  year={2020},
  volume={},
  number={},
  pages={2225-2232}
  }

@INPROCEEDINGS{11383635,
  author={Meddah, Leila and Imache, Rabah and Djerbi, Rachid},
  booktitle={2025 International Conference on Artificial Intelligence and Innovative Applications (AIIA)}, 
  title={Decentralized Multi Agent Reinforcement Learning for Community Detection in Social Network}, 
  year={2025},
  volume={},
  number={},
  pages={1-8}
  }

@INPROCEEDINGS{11582825,
  author={Fu, Chengzhou and Hu, Lingzhi and Tang, Feiyi and Zhou, Yunfeng and Lin, Ronghua},
  booktitle={2026 13th International Conference on Machine Intelligence Theory and Applications (MiTA)}, 
  title={MVRL-CD: Multi-View Reinforcement Learning for Community Detection with Adaptive Structural Optimization}, 
  year={2026},
  volume={},
  number={},
  pages={1-9},
  doi={10.1109/MiTA69365.2026.11582825}
  }

@INPROCEEDINGS{10831561,
  author={Wei, Wenhong and Meng, Yi and Li, Qingxia},
  booktitle={2024 IEEE International Conference on Systems, Man, and Cybernetics (SMC)}, 
  title={A Novel Reinforcement Learning Multi-Objective Community Detection Algorithm with $\epsilon$-Gradient-Greedy Strategy}, 
  year={2024},
  volume={},
  number={},
  pages={3683-3688}
}

@ARTICLE{11206366,
  author={Zhao, Hong and Huang, Haonan and Cui, Zhiya and Li, JianYu and Liu, Jing},
  journal={IEEE TCSS}, 
  title={Multiagent Reinforcement Learning Aided Multiobjective Evolutionary Algorithm With Local Higher-Order Information for Community Detection}, 
  year={2026},
  volume={13},
  number={2},
  pages={1912-1924}
  }

@Article{a19060484,
AUTHOR = {He, Wencai and Peng, Zhijie and He, Yuanbin and Zhang, Ziyu and Zhang, Mingshen and Zhu, He},
TITLE = {GCR-Net: Stable Reinforcement Learning for Community Detection with Unknown Community Count in Attributed Networks},
JOURNAL = {Algorithms},
VOLUME = {19},
YEAR = {2026},
NUMBER = {6},
ARTICLE-NUMBER = {484},
URL = {https://www.mdpi.com/1999-4893/19/6/484},
ISSN = {1999-4893},
DOI = {10.3390/a19060484}
}

@inproceedings{vanHasselt2016DoubleDQN,
  title     = {Deep Reinforcement Learning with Double Q-Learning},
  author    = {van Hasselt, Hado and Guez, Arthur and Silver, David},
  booktitle = {Proceedings of the AAAI Conference on Artificial Intelligence},
  volume    = {30},
  number    = {1},
  pages     = {2094--2100},
  year      = {2016}
}

@inproceedings{perozzi2014deepwalk,
  title={Deepwalk: Online learning of social representations},
  author={Perozzi, Bryan and Al-Rfou, Rami and Skiena, Steven},
  booktitle={Proceedings of the 20th ACM SIGKDD international conference on Knowledge discovery and data mining},
  pages={701--710},
  year={2014}
}

@Article{Arrar2024,
author={Arrar, Djihad
and Kamel, Nadjet
and Lakhfif, Abdelaziz},
title={A comprehensive survey of link prediction methods},
journal={The Journal of Supercomputing},
year={2024},
month={Feb},
day={01},
volume={80},
number={3},
pages={3902-3942},
issn={1573-0484}
}

@article{li2024comprehensive,
  title={A comprehensive review of community detection in graphs},
  author={Li, Jiakang and Lai, Songning and Shuai, Zhihao and Tan, Yuan and Jia, Yifan and Yu, Mianyang and Song, Zichen and Peng, Xiaokang and Xu, Ziyang and Ni, Yongxin and others},
  journal={Neurocomputing},
  volume={600},
  pages={128169},
  year={2024},
  publisher={Elsevier}
}

@book{han2008resource,
  title={Resource allocation for wireless networks: basics, techniques, and applications},
  author={Han, Zhu and Liu, KJ Ray},
  year={2008},
  publisher={Cambridge university press}
}

@article{freitas2022graph,
  title={Graph vulnerability and robustness: A survey},
  author={Freitas, Scott and Yang, Diyi and Kumar, Srijan and Tong, Hanghang and Chau, Duen Horng},
  journal={IEEE Transactions on Knowledge and Data Engineering},
  volume={35},
  number={6},
  pages={5915--5934},
  year={2022},
  publisher={IEEE}
}

\end{document}